\documentclass{aa}
\usepackage{graphicx}
\usepackage{newtxtext,newtxmath}
\usepackage{xspace}
\usepackage{bm}
\usepackage{longtable}
\usepackage{comment}
\RequirePackage[colorlinks=true,linkcolor=blue,citecolor=blue,urlcolor=blue]{hyperref}

\newcommand{\msun}{\,M$_{\odot}$\xspace}
\newcommand{\msunkpcsq}{\,M$_{\odot}$\,kpc$^{-2}$\xspace}

\begin{document}

\interfootnotelinepenalty=10000 

\title{The formation of dense stellar clusters in the VESTRAL\\star-by-star cosmological simulations of early Universe galaxies}
\titlerunning{Star clusters in VESTRAL}
\author{Dylan Nelson$^{1,2}$\thanks{E-mail: \href{mailto:dnelson@uni-heidelberg.de}{dnelson@uni-heidelberg.de}}
\and Annalisa Pillepich\inst{3}
\and Matthew C. Smith\inst{4}
\and Ralf Klessen\inst{1}
\and Simon C. O. Glover\inst{1}
}

\institute{Universit\"{a}t Heidelberg, Institut f\"{u}r Theoretische Astrophysik, Zentrum f\"{u}r Astronomie, AU-Str. 2, 69120 Heidelberg, Germany \label{1}
\and Universität Heidelberg, Interdisziplinäres Zentrum für Wissenschaftliches Rechnen, INF 205, 69120 Heidelberg, Germany \label{2}
\and Max-Planck-Institut f\"{u}r Astronomie, K\"{o}nigstuhl 17, 69117 Heidelberg, Germany \label{3}
\and Max-Planck-Institut f\"{u}r Astrophysik, Karl-Schwarzschild-Str. 1, 85741 Garching, Germany \label{4}
}

\abstract{
We investigate the formation of dense star clusters in the first billion years of cosmic time using the new VESTRAL simulations: high-resolution, star-by-star cosmological hydrodynamical realizations of high-redshift galaxies. We link galaxy-scale gas assembly to parsec-scale, discrete, IMF-sampled star formation and feedback, and connect to recent JWST observations that can now resolve compact star-forming structures on the scales of parsecs to tens of parsecs at $z \gtrsim 6$. Our simulated galaxies naturally form thousands of dense star clusters from $5.5 < z < 14$. We focus on stellar clusters with masses from $\sim 100$\msun to $\sim 10^5$\msun, and half-mass radii ranging from $0.05 - 20$\,pc. Our star-by-star evolutionary models result in remnant populations of white dwarfs, neutron stars, and black holes up to $\sim 80$\msun. Star cluster formation is highly stochastic in time, and preferentially occurs in extreme, high-pressure environments generated by mergers, inflows, turbulence, and rapid gas compression. Their formation is rapid, with mean age spreads of only $\sim 100$\,kyr, accompanied by prompt and complete gas expulsion. Our star clusters tend to be long-lived and survive on $\gtrsim 100$\,Myr timescales, due in part to unresolved internal dynamical relaxation as a result of our softened gravity. Nonetheless, we demonstrate that the star cluster formation efficiency $\Gamma$ is connected to (time-dependent) galactic properties including mass, with a possible non-monotonic dependence on star formation rate surface density. $\Gamma$ also decreases with cluster age, in qualitative agreement with observations. Overall, by resolving the collapse of gas to $\sim 0.1$\,pc scales, as well as the interactions of individual stars with their surrounding ISM, our simulations highlight the extraordinarily clustered and compact nature of high-redshift star formation.
}

\keywords{galaxies: star clusters -- galaxies: high-redshift -- galaxies: evolution -- galaxies: formation}

\maketitle


\section{Introduction}

Clustered star formation is common, and may even be the dominant way in which stars form in the Universe \citep{lada03}. Over the first billion years of cosmic time, galaxies are preferentially gas rich, metal poor, compact, and subject to short time-scale dynamics and interactions \citep{robertson23b,stark25}. The high pressure interstellar medium (ISM) is an ideal nursery for the intense and rapid formation of dense star clusters \citep[see reviews by][]{portegies10,longmore14}. As a result, the impact of star formation and stellar feedback on small-scales on the global growth and evolution of galaxies is directly modulated by its clustering \citep{krumholz14,krumholz19}. A coherent picture of high redshift galaxy formation therefore depends on the connection between the formation of bound star clusters and their larger-scale galactic environments.


Observationally, galaxies in the early Universe have recently become accessible in great detail in the rest-frame UV and optical due to the James Webb Space Telescope \citep{finkelstein23,eisenstein26}. Deep imaging as well as spectroscopy at $z \gtrsim 6$, i.e. throughout the Epoch of Reionization (EoR), shows that early galaxies are frequently clumpy, irregular, and compact, suggesting that star formation is concentrated and clustered in high density regions \citep{chen23,robertsborsani23,adamo24} as well as highly stochastic i.e. bursty in time \citep{endsley24,endsley25,looser25,robertsborsani26}. 

The observational identification and characterization of stellar clusters at high redshift is a significant challenge. Even with JWST, gravitationally lensed systems with high magnification are needed to resolve parsec scales \citep{castellano22}. Using this technique, recent JWST results on strongly magnified $z \sim 6-10$ galaxies have discovered frequent massive stellar clumps \citep{vanzella23,adamo24,mowla24}. These are characterized by small sizes, young ages, low metallicity, minimal dust attenuation, and stellar cluster masses ranging from $\lesssim 10^4 - 10^7$\msun. In particular, \citet{adamo24} identify five star clusters within a region of $\sim 70$\,pc at $z = 9.6$ with ages $\lesssim 50$\,Myr, inferred masses of $\sim 10^6$\msun and sizes of $\sim 1$\,pc, suggesting surface densities approaching $10^5 \,\rm{M_\odot\,pc^{-2}}$. As relatively massive, gravitationally bound stellar systems \citep{abdurrouf26}, they are potentially the direct progenitors of low-redshift globular clusters (GCs). Galaxies such as GN-z11 may itself be a direct progenitors of GCs, as suggested by its unique chemistry \citep{senchyna24}.

At slightly lower redshift, \citet{mowla24} identify ten star clusters with masses of $\sim 10^5 - 10^6$\msun that comprise roughly half of the total stellar mass of their parent $z=8.3$ galaxy \citep[see also][]{bradac25,nakane26}. Similarly, \citet{vanzella23} identify six clusters in a $z\sim6$ system with sizes as small as $\sim 1$\,pc and ages ranging from $1-30$\,Myr that appear to follow a progression of spatially coherent star formation. Such compact clusters can have steep UV slopes and offset Lyman-$\alpha$ emission \citep{messa25}, suggesting the presence of massive stars, the escape of ionizing radiation, and a potentially important contribution to the reionization of the Universe \citep{vanzella24,prietojimenez25}. They may naturally form out of turbulent gaseous disks, already in place by $z \gtrsim 6$ \citep{nelsone24,danhaive25,anirudh27}, that are gravitationally unstable and subject to local instabilities that lead to efficient cluster formation \citep{fujimoto25}. In addition, star clusters may be primary sites for intermediate mass black hole \citep[IMBH;][]{greene20,inayoshi20,haberle24} formation, via stellar collisions \citep{portegies2002,gurkan04,giersz15} and hierarchical black hole mergers \citep{miller02,antonini19,mapelli21}. 



Even with gravitational lensing, small clusters $\lesssim 20$\,pc in extent could be blends of multiple star clusters, compromising measurements of mass, size, and especially density \citep{claeyssens26}. In addition, faintness generally precludes spectroscopy \citep[see][]{messa26}, and detection and characterization of high redshift star clusters is based on photometric data with correspondingly large systematic uncertainties in the inference of some physical quantities \citep{adamo23}. Understanding the demographics and physical properties of star clusters in the first billion years therefore remains of great importance.


There are several modeling approaches to study the formation and evolution of star clusters from a theoretical perspective. Analytically, many of the core dynamical phenomena related to clusters and cluster disruption are now well established \citep{king66,spitzer87}. More holistic semi-analytic theoretical arguments connect clusters to galaxies \citep{chen25}, suggesting for instance that cluster coalescence at high redshift may explain the enigmatic Little Red Dots (LRDs) of JWST \citep{dekel25}. Grounded in numerical simulations of structure formation, semi-analytical models of galaxy formation have recently also been extended to include the formation and evolution of star clusters \citep{delucia24,hoyer26}.

However, the evolution of star clusters is in large part due to small-scale gravitational dynamics. In addition to stellar evolution and stellar mass loss, star clusters evolve as self-gravitating systems, driven by two-body relaxation. This makes Monte Carlo \citep{henon71,giersz13} and direct N-body methods \citep{baumgardt03,wang20b,arcasedda24,rantala24} key tools. Both can resolve important internal dynamical processes: evaporation, where stars in the tail of the velocity distribution have $v > v_{\rm esc}$; core collapse, where energy transfers from inner to outer regions; mass segregation, where more massive stars preferentially sink towards the cluster center; interactions of binaries with other cluster stars, resulting in net heating, and possible ejection; stellar collisions; and tidal disruptions \citep{portegies10}. In addition, external tidal perturbations from more massive gas clouds, clusters, or galaxies/disks all produce tidal shocks that can shape star cluster evolution \citep{spitzer58,gieles06}.


Beyond gravitational dynamics, hydrodynamical simulations of star cluster formation are needed to connect their initial formation from collapsing gas to their subsequent evolution \citep{klessen98,bate03}. Idealized simulations range from individual clouds and cloud-cloud collisions \citep{gavagnin17,li19,ballone20,grudic21,polak24a}, to tall-box patches of the ISM \citep{haid19,sike26}, to global galactic disks \citep{hislop22} and galaxy-galaxy mergers \citep{teyssier10,renaud15}. Of this last category, the GRIFFIN project achieves few solar mass resolution and shows how the details of star cluster formation depend on how star formation is modeled \citep{hislop22}, and how small age spreads and low gas fractions reflect prompt and efficient expulsion of gas \citep{lahen20} that result in ISM enrichment \citep{lahen23}. However, cluster structural properties i.e. sizes, the size-mass relation, and stellar density, may be at odds with observed clusters \citep{lahen23}. Recent extensions that include collisional rather than softened dynamics produce substantially different cluster properties \citep{lahen25}, suggesting that resolving strong gravitational interactions between individual stars is crucial for cluster evolution \citep[see also][]{dinnbier20,fujii21b}. In addition, population level statistics such as the cluster formation efficiency (CFE) and cluster mass function are sensitive to the details of stellar feedback \citep{andersson24}. 








Cosmological simulations of galaxies with the resolution and physics necessary to resolve star cluster formation are challenging. Large-volume simulations such as IllustrisTNG do not follow the cold, turbulent ISM at either the densities or spatial scales relevant for cluster formation \citep{springel03,pillepich18a}. One approach is to use sub-grid cluster models, that apply semi-analytic type cluster formation and evolution models at the scale of stellar population particles. Doing so on-the-fly, E-MOSAICS \citep{pfeffer18} and EMP-Pathfinder \citep{reinacampos22} demonstrate how cluster demographics connect to galaxy assembly histories and long-term galaxy dynamics \citep[see also][]{reinacampos25,guerra26}, also enabling population-level comparisons with JWST star cluster observations \citep{pfeffer25}. These approaches supplement the collapse and formation process, resolved in the hydrodynamical calculations, with additional models for the (unresolved) dynamical evolution and disruption \citep{renaud17,li17b,li18,li19b}. Star particles in cosmological simulations can also be followed and tagged as cluster candidates purely in post-processing \citep{bekki03,doppel23}.

The formation of star clusters can be directly resolved in cosmological hydrodynamical simulations that capture the first epochs of star formation \citep[Pop III clusters;][]{boley09,clark11,greif11,prole22,williams25}. Resolving the subsequent evolution of these halos, and the galaxies that form therein, to the end of reionization and even to $z=0$ is yet more challenging. Recently, the EDGE simulations \citep{rey19,agertz20} have shown the formation of star clusters with $z=0$ properties consistent with present day GCs \citep[see also][]{pascale26}. In these simulations, clusters tend to form at the centers of dwarf galaxies, or as the result of mergers and merger-driven compression \citep{taylor25}. 

At high redshift, \citet{kim18b} identify the formation of star clusters due to proto-galaxy mergers at $z \sim 5-7$ in early FIRE-1 simulations. Similarly, \citet{ma20} present a suite of $z \gtrsim 5$ FIRE-2 simulations and reveal a prodigious formation of dense, gravitationally bound star clusters in galaxies with $10^7 < M_\star / \rm{M}_\odot < 10^{10}$. These proto-GC candidates form in high-pressure clouds due to feedback and/or turbulence-driven compression. Star clusters also form in FIRE-2 simulations of lower mass galaxies, depending strongly on details of the star formation and early stellar feedback model assumptions \citep{sameie23}. At even higher resolution, SIRIUS is a star-by-star explicit IMF sampling model that has been applied in cosmological simulations of high-redshift dwarf galaxies \citep{hirai21,hirai25}, where ultra-compact star formation produces $z \sim 6$ galaxies with $M_\star \simeq 10^9$\msun and $\sim 10$s of parsec sizes, similar to ultra-compact dwarfs \citep{lin26}. The SIEGE simulations also model feedback from individual stars, and find that high star formation efficiencies and realistic i.e. continuous rather than instantaneous early stellar feedback are key requirements \citep{calura22,calura25}.


Overall, these studies demonstrate that bound star clusters can form naturally in dense, high-redshift galaxy environments. However, resolving star cluster formation in models remains a forefront challenge. Existing efforts remain limited in terms of: (i) numerical resolution and dynamic range towards small-scales; the physical realism of their (ii) models for star formation and (iii) stellar feedback, from winds and early energy channels to supernovae and radiation; and in their (iv) gas-phase physics for ISM cooling and chemistry. In this work we investigate the formation and evolution of star clusters in the new high-resolution VESTRAL star-by-star cosmological hydrodynamical simulations of high redshift galaxy formation. The paper is organized as follows: Section \ref{sec_methods} describes the simulation and our methodology, while Section \ref{sec_results} presents our main results. Section \ref{sec_discussion} discusses the key complexities and caveats, and we summarize and conclude in Section \ref{sec_conclusions}.


\section{Methods} \label{sec_methods}

\subsection{The simulation suite and galaxy sample}

VESTRAL is a series of `zoom' simulations of high-redshift galaxies run until $z=5.5$ and the end of the epoch of reionization, corresponding to the first billion years of cosmic evolution. We run eleven individual zoom simulations, each focusing on a single `primary' galaxy. The primary halos are selected from TNG50 \citep{nelson19b,pillepich19} at $z=5.5$ (with the exception of h31619, selected at $z=3$), choosing halos randomly in several halo mass bins, subject to an isolation criterion \citep[see][]{nelson27a}.\footnote{A twelfth zoom-in region, h268, selected at $z=0$ as the progenitor of a Milky Way-like galaxy, is not currently run at high resolution, and is not considered here \citep[see][]{nelson27a}.}. Besides their primary galaxies, the zoom-in regions contain many other galaxies, especially at earlier times. Our simulated galaxies have stellar masses ranging from $10^4 < M_\star / \rm{M}_\odot < 10^9$, corresponding to $10^8 < M_{\rm halo} / \rm{M}_\odot < 10^{10}$, and include a diverse mixture of stellar morphologies by $z=5.5$, from compact spheroids, to irregular associations of star clusters, to extended and disk-like systems. 

Every simulation is run at three levels of increasing numerical resolution, that we label L14, L15 and L16. In this work we focus our analysis exclusively on L16, and use the lower resolution counterparts to assess resolution convergence. We therefore consider four lower mass VESTRAL halos at $z=5.5$ (h219612, h311384, h446076, and h539722), together with four higher mass halos at $z \sim 9-11$ (h15581, h23908, h31619, and h73172), the redshift to which they are currently available. The smallest halo of VESTRAL (h844537) has no star clusters and so we do not consider it here.\footnote{The simulation names refer to the halo IDs as selected from TNG50 at $z=5.5$ \citep[see][]{nelson27a}.} At L16, the simulations have a baryon mass resolution of $m_{\rm baryon} = 3$\msun and a dark matter particle mass resolution of $m_{\rm DM} = 16$\msun. Gravitational softenings for the different matter components are $\epsilon_{\rm DM} = 18$\,cpc, $\epsilon_{\star} = 0.4$\,cpc, and adaptive for gas down to a minimum of $\epsilon_{\rm gas,min} = 0.3$\,cpc.\footnote{With respect to L16, spatial resolution is a factor of two lower, and mass resolution a factor of 8 worse, for L15, and again for L14.} For reference, at $z=6$, the corresponding values in physical parsecs are $\epsilon_{\rm DM} = 2.6$\,pc, $\epsilon_{\star} = 0.06$\,pc, and $\epsilon_{\rm gas,min} = 0.04$\,pc. The mean gas cell size above a density threshold of $n_{\rm H} > 100\,\rm{cm}^{-3}$, characteristic of the spatial resolution in the dense, star-forming ISM, is $\overline{\Delta x}_{\rm gas,n_{\rm H}>100} \simeq 0.5$\,pc. This enables us to resolve the formation of star clusters down to $\sim 100$\msun and to $\mathcal{O}(\rm{pc})$-scale sizes.

\subsection{The physical model} \label{sec_model}

Our numerical foundation is the AREPO moving-mesh code \citep{springel10} which solves the equations of ideal, continuum magnetohydrodynamics (MHD) using a Godunov finite-volume scheme discretized on an unstructured, moving, Voronoi tessellation \citep{pakmor11,pakmor13}. Self-gravity uses the TreePM approach with a Hamiltonian-splitting based hierarchical gravity solver \citep{springel21}. An on-the-fly shock finder \citep{schaal15} and our fiducial inclusion of Monte Carlo Lagrangian tracer particles \citep{genel13,nelson13} provide additional information.

On top of this numerical foundation we employ a new physical model for galaxy formation physics designed for star-by-star, highly resolved simulations. The foundation is the Imladris model \citep{smith26} to which additions and changes are described in the introductory VESTRAL paper \citep{nelson27a}. A thorough description of all the model aspects can be found in those works, and we only briefly summarize them here. 

We use a non-equilibrium primordial chemistry, coupled to tabulated metal cooling, based on Grackle \citep{smith17}. A nine species network explicitly follows H, H$^+$, H$^-$, H$_2$, H$_2^+$, He, He$^+$, He$^{++}$, and e$^{-}$, in the presence of a time-variable and spatially uniform UV + X-ray background \citep[UVB;][]{fg20}. Our CLOUDY models for metal cooling include a density (and frequency) dependent shielding of the UVB at high densities \citep[following][]{rahmati13,nelson23}. During the simulation itself we account for self-shielding of HI and HeI (but not HeII), and include heating from the photo-dissociation of H$_2$ by Lyman-Werner photons, and the UV pumping of H$_2$. Self-shielding of H$_2$ is based on \citet{wolcott19}. We adopt an initial metallicity floor of $Z_0 = 10^{-4} \,Z_\odot$. We do not explicitly model dust, but assume an empirical metallicity-dependent dust to gas ratio \citep[DGR;][]{remy14} for dust-related processes including H$_2$ formation, gas-dust grain heating, photoelectric (PE) heating, and recombination onto dust grains.

Dense gas forms stars when it becomes locally unstable to gravitational collapse. In particular, stars can form when the local (per-cell) Jeans mass $M_{\rm J} = \pi^{5/2} c_{\rm s}^3 / (6 G^{3/2} \rho^{1/2} )$ falls below $N_{\rm J} = 8$ times the gas cell mass, i.e. star formation occurs when the Jeans length is no longer resolved by two cell lengths or more. At this point, star formation proceeds with a constant efficiency of $\epsilon_{\rm SF} = 1$ per free-fall time $t_{\rm ff} = (3 \pi / 32 G \rho)^{1/2}$. The resulting star formation rate (SFR) is $\dot{\rho}_\star = \epsilon_{\rm SF} (\rho / t_{\rm ff})$. Gas is immediately converted into stars when the ratio $(M_{\rm J} / m_{\rm gas}) < 1/2$, or when the physical gas density exceeds $n > 10^6 \rm{cm}^{-3}$. In either case, a newly formed star waits a free-fall time before its stellar evolution begins. Gas with a given SFR stochastically forms stars by explicitly sampling from the \citet{kroupa01} initial mass function (IMF), in the range $0.08$\msun to $150$\msun, following all stars above either $5$\msun (L15 and below) or $3$\msun (L16) individually. Our high resolution `individual star' or `star-by-star' runs (L15 and L16) represent all individual massive stars as individual star particles, while additional star particles represent the combined populations of lower mass stars \citep[see][]{smith26}.

Stellar mass and metal return, radiation and energetics use star-by-star stellar evolution models. The stellar tracks including yields are from the publicly available PARSEC v2 tables for non-rotating stars \citep{nguyen22,costa25}. As a function of zero age main sequence mass and metallicity, we tabulate and use stellar lifetimes, ionizing photon ($>13.6$\,eV) rate, luminosity in the $6-11.2$\,eV and $11.2-13.6$\,eV (Lyman-Werner) FUV (PE) bands, the end-of-life fate, and yields. These include (`early') stellar winds from massive and asymptotic giant branch (AGB) stars, and supernova (SN) ejecta. Radiative outputs combine Tlusty \citep[including OSTAR2002 and BSTAR2006;][]{lanz03,lanz07} and Kurucz \citep{castelli04} models and we adopt main sequence time-average values over the lifetime of each star. We explicitly track the production and evolution of the following 27 chemical species: H, He, C, N, O, F, Ne, Na, Mg, Al, Si, P, S, Cl, Ar, K, Ca, Sc, Ti, V, Cr, Mn, Fe, Co, Ni, Cu, and Zn \citep[yields based on][]{ritter18,goswami22,costa25}.

Individual, time-resolved supernovae each inject mass, metals, and $10^{51}$\,erg of total energy into the surrounding gas. For simplicity, we intentionally assume that core-collapse SN (CCSNe) and pair-instability SNe (PISN) are all equivalent and explode with this constant energy. Stars with masses of $8$\msun $-$ $24$\msun explode as CCSNe. We employ a hybrid thermal-momentum scheme, where feedback is deposited as a pure thermal energy injection into the single parent gas cell if the Sedov-Taylor phase is resolved \citep[following][]{kim15}. At the (high) resolutions of the present simulations, this is typically the case. We include type Ia supernovae, based on a power-law delay time distribution \citep{maoz12}. Each SNIa explosion releases an ejecta mass of $1.375$\msun and metal yields according to the W7 model \citep{mori18}. We enforce that SNIa can only be produced by stars with masses between $3-8$\msun, to guarantee that mass return can succeed (lower limit) and to avoid the CCSNe regime (upper limit). Stars also return mass, metals, momentum, and energy in the form of winds. We assume these winds are momentum conserving, and adopt constant velocities of $200 \,\rm{km \,s^{-1}}$ ($15 \,\rm{km \,s^{-1}}$) for high-mass (AGB) winds, although their momentum output typically has little impact, even if these velocities are boosted by an order of magnitude \citep[see][]{smith26}.

We treat the radiation emitted by stars. First, massive stars can ionize their local environments. We handle ionizing radiation from stars i.e. photoionization feedback with an approximate method based on overlapping, anisotropic Str\"{o}mgren-like balance. HII regions extend until the ionizing photon rate equals the recombination rate (up to a maximum size of 50\,pc), wherein $n > 1 \,\rm{cm}^{-3}$ gas is heated to a constant temperature of $10^4$\,K, and all hydrogen is ionized. In addition, we also follow the non-ionizing interstellar radiation field (ISRF) in two bands: Lyman-Werner ($11.2-13.6$\,eV) and FUV ($6-11.2$\,eV). We use a tree-based, optically-thin scheme including attenuation at the source star and receiving gas cells based on local Jeans lengths, and local dust attenuation \citep{smith21}. These dust-attenuated radiation fields are used to model photoelectric heating, photodissociation, and H$_2$ related chemistry.

We include a simple halo-based model for the formation of massive black holes (BHs), creating $M_{\rm seed} = 1000$\msun black holes (i.e. intermediate mass black holes) in every dark matter halo with a mass exceeding $M_{\rm FoF} = 10^8$\msun. This seed is far more massive than our baryon resolution, so it acquires its mass from the surrounding gas cells at formation, such that its initial dynamical mass is equal to its actual mass \citep{nelson27a}. Massive BHs are sink particles that accrete gas from their local environments, based on the Bondi-Hoyle-Lyttleton gas accretion rate, $\dot{M}_{\rm BHL} = 4 \pi G^2 M_{\rm BH}^2 \rho / (c_{\rm s}^2 + v_{\rm rel}^2)^{3/2}$ where $\rho$, $c_{\rm s}$ and $v_{\rm rel}$ are the kernel-weighted, local neighborhood values of gas density, sound speed, and relative velocity \citep{springel05}. The BH growth rate is then $\dot{M}_{\rm BH} = (1 - \epsilon_{\rm r}) \dot{M}_{\rm BHL}$ with $\epsilon_{\rm r} = 0.1$ a constant radiative efficiency, limited to ten times the Eddington rate $\dot{M}_{\rm Edd} = 4 \pi G M_{\rm BH} m_{\rm p} / (\epsilon_{\rm r} \sigma_{\rm T} c)$. Gas accretion is limited to a maximum radius of $10$\,pc (in L16, slightly larger at lower resolution), such that BHs in gas poor environments will not accrete from distant gas, and can be in a supply-limited accretion regime \citep[see][for details]{nelson27a}.

Black hole dynamics occur naturally due to resolved gravitational forces, i.e. we do not use any repositioning scheme to artificially pin BHs at galaxy centers, as is required at lower resolution \citep[e.g. in EAGLE;][]{schaye15}. In addition, we do not add any sub-grid dynamical friction, as this becomes self-consistently captured, particularly at L16 resolution. We treat BH-BH binary mergers as prompt events, irrespective of relative velocity, as soon as one BH is within the neighborhood of another. Black hole feedback follows a pure thermal feedback approach \citep[as in Illustris and TNG;][]{sijacki15,weinberger17}, with a continuous energy injection rate $\dot{E}_{\rm high} = \epsilon_{\rm r} \epsilon_{\rm f} \dot{M}_{\rm BH} c^2$ where $\epsilon_{\rm f} = 0.05$ is the coupling efficiency. 

\subsection{Substructure and Star Cluster Identification}

\begin{figure*}
\centering
\includegraphics[angle=0,width=1.0\textwidth]{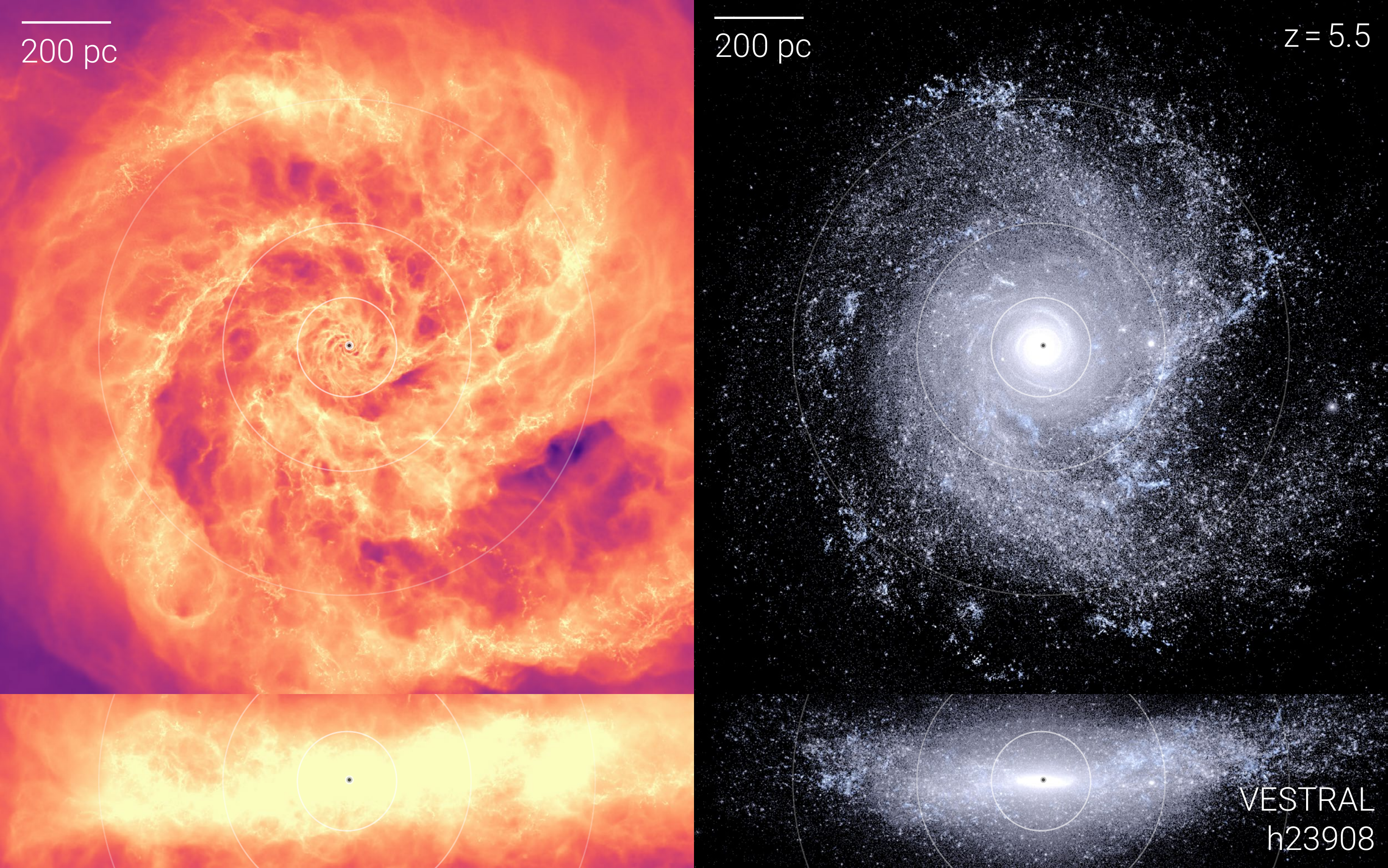}
\caption{ Visualization of a single VESTRAL galaxy (h23908\_L15 at $z=5.5$), showing gas density (left) and a mock JWST stellar light image (right). This system has a high axis ratio, disk-like morphology, particularly in its stars, and so we orient the disk and show face-on (top) and edge-on views (bottom). The three circles show twice, five times, and ten times the stellar half mass radius, and the panels are 1.6\,pkpc across. The gas mass surface density color range is $10^5$\msunkpcsq to $10^{8.5}$\msunkpcsq. The black circle outlined in white is a massive black hole in this galaxy.
 \label{fig_vis_single}}
\end{figure*}

Dark matter halos and galaxies are identified by first using the friends-of-friends algorithm to locate associations of dark matter particles \citep{davis85}. Then, \textsc{SUBFIND} is applied to each halo to locate and characterize gravitationally-bound subhalos \citep{springel01}. Galaxies are defined as subhalos containing non-zero stellar mass. We track subhalos through time using \textsc{SubLink} merger trees \citep{rodriguezgomez15}.

To identify bound stellar clusters we employ the same \textsc{SUBFIND} algorithm, which is already well-suited to the identification of gravitationally bound associations that are potentially hierarchical, i.e. galaxies can contain clusters, and clusters can contain sub-clusters. In particular, we define star clusters as all non-central subhalos with non-zero stellar mass. By construction, this excludes the stellar systems at the centers of galaxies, i.e. nuclear star clusters, which we study in a companion paper (\textcolor{blue}{Pillepich et al. in prep)}. We also require the subhalos to be dark matter free ($M_{\rm DM} / M_\star < 0.01$), to remove satellite galaxies of cosmological origin. These otherwise would make a small addition to our sample at the high-mass end.

We adopt a \cite{planck2015_xiii} cosmology with $\Omega_{\Lambda,0}=0.6911$, $\Omega_{m,0}=0.3089$, $\Omega_{b,0}=0.0486$, $\sigma_8=0.8159$, $n_s=0.9667$ and $h=0.6774$. 

\subsection{Cluster Evolution Model} \label{subsec_model}

In this work we study the evolution of star clusters in the actual VESTRAL hydrodynamical simulations. In addition, we also consider a different, simple model for the evolution of the mass and size of star clusters, based primarily on results from the DRAGON-II simulations \citep{arcasedda24,arcasedda26}. In particular, we parameterize the mass loss and size expansion of a cluster as 
\begin{equation} \label{eqn_mevo}
    M_{\rm cl} = M_{\rm cl,0} \left( 1 + \alpha_{\rm M} \frac{t}{t_{\rm relax}} \right)^{-\beta_{\rm M}}
\end{equation}
\begin{equation} \label{eqn_revo}
    R_{\rm cl} = R_{\rm cl,0} \left( 1 + \frac{t}{\alpha_{\rm R}  t_{\rm relax}} \right)^{\beta_{\rm R}}
\end{equation}
\noindent where $t_{\rm relax}$ is the initial (half mass) relaxation time, 
\begin{equation} \label{eqn_trelax}
    \frac{t_{\rm relax}}{\rm{32 \,Myr} } = \left( \frac{1}{m_\star \Lambda} \right)  \left( \frac{M_{\rm cl}}{10^4 \,\rm{M}_\odot} \right)^{1/2} \left( \frac{R_{\rm cl}}{\rm{0.5 \,pc}} \right)^{3/2}
\end{equation}
\noindent where $m_\star$ is the mean star mass, taken as $0.5$\msun and $\ln \Lambda = \ln{(\gamma_n N)}$ is the Coulomb logarithm, adopting $\gamma_n = 0.02$ given our Kroupa IMF, $N$ is the number of stars, and $\alpha_{\rm M} \sim 0.3, \beta_{\rm M} \sim 0.3, \alpha_{\rm R} \sim 0.7, \beta_{\rm R} \sim 0.6$ are four fit parameters\footnote{Note that the scaling of radius with $(t / t_{\rm relax})^{2/3}$ is not only a fit, but also a robust result from first principles, based on self-similar evolution after core collapse and the virial theorem \citep{elson87}.} that we linearly interpolate as a function of cluster mass and half-mass radius. Low-mass clusters have shorter relaxation times, and evolve faster, than their more massive counterparts \citep{gieles10}. 

This model includes the following effects: internal dynamics, stellar mass loss, and external perturbations, under the assumptions and configuration of the idealized N-body setups. However, only the internal stellar dynamics, driven by strong two-body interactions, are fundamentally missing in our simulations. Cluster mass evolution due to the mass loss of individual stars due to stellar evolution is self-consistently captured, as is the complex gravitational potential and tidal field of the evolving host galaxies. To apply this model, we therefore obtain the `initial' mass and size of each cluster, defined as the maximum past mass along the \texttt{Sublink\_gal} merger tree, and the half-mass radius at that time of maximum mass. The maximum past mass is more robust than the mass of the cluster (i.e. subhalo) at its first appearance in the tree, as there are clearly cases where the cluster continues to grow after its initial identification. Defining the initial mass instead as the sum of the initial masses of all the evolved member stars results in broadly similar values. This initial mass and size are then evolved according to Eqns. \ref{eqn_mevo} and \ref{eqn_revo}, independent of any actual evolution of these quantities in the simulation. Below, we contrast the resulting properties of the star cluster population against the intrinsic simulation properties.


\section{Results} \label{sec_results}

The characterization of stellar morphology in terms of half-mass (or half-light) radii is the simplest summary statistic possible. There is substantial additional structure in the distribution and spatially resolved properties of the constituent stars. To emphasize the small-scale complexity that we see in the VESTRAL simulations, Figure \ref{fig_vis_single} visualizes a single galaxy at $z=5.5$. We contrast the gas surface mass density (left) to a mock stellar light image (right). The stellar component of this galaxy is highly flattened and disk-like, so we perform a rotation based on the moment of inertia tensor, and show both face-on (top) and edge-on (bottom) views. 

In the inner region, the stellar distribution is smoother than the outskirts, and shows a well-defined thin-disk morphology with clear spiral arms, reminiscent of low-redshift disk galaxies. In all four panels, the black circle outlined in white shows the location of the (only) massive black hole in this halo. In general, it is not located in the very center of the galaxy, but orbits throughout the disk region due to its resolved gravitational dynamics.

In the gas we see significant clumping, as well as small-scale cloud-like and filamentary like structure. Notably, small and compact stellar clusters are also numerous and found throughout the galaxy. By eye it is apparent that they span a large range of masses, and sizes. It is also evident that they make up a large fraction of the total stellar mass, particularly beyond twice the stellar half mass radius. The main goal of this work is a detailed look at the formation and properties of these simulated star clusters.

\subsection{Star Cluster Demographics}

\begin{figure*}
\centering
\includegraphics[angle=0,width=0.8\textwidth]{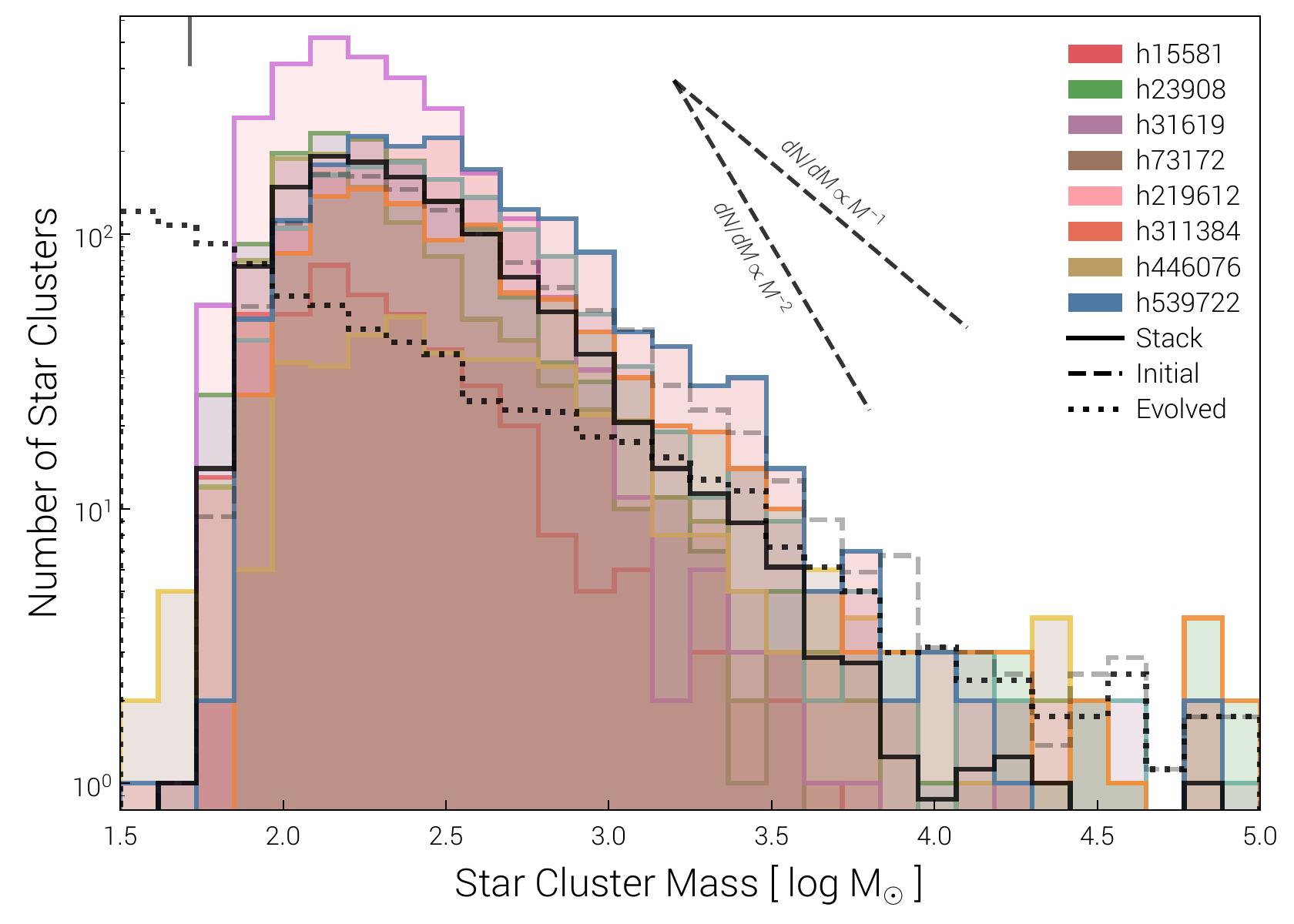}
\caption{ Star cluster mass function, for each VESTRAL galaxy in our sample (filled colored histograms), as well as the stacked mean mass function (solid black). For comparison, we include the distribution of initial cluster masses, semi-analytically evolved masses (see text), and the canonical slope of $\rm{d}N/\rm{d}M \propto M^{-2}$, and $\propto M^{-1.0}$. There is little significant mass evolution of the clusters, except at the high-mass end, where the declining abundance of massive clusters is consistent with this power-law slope. The turnover at $M_{\rm cl} \sim 10^{2.2}$\msun mostly reflects our numerical resolution limit, and potentially also the difficulty in initially forming and/or the short time-scale disruption of such low-mass clusters. For reference, the twenty particle/cell limit for Subfind-identified subhalos is marked by the short vertical line at the top edge of the panel (i.e. twenty times the mean baryon mass resolution), although the sampling of the IMF within such clusters is highly stochastic.
 \label{fig_clusters_massfunc}}
\end{figure*}

Figure \ref{fig_clusters_massfunc} shows the star cluster mass function in VESTRAL galaxies. Each colored histogram shows results from one halo, in addition to the population stacked mean (black solid line). The richness of the star cluster population is a strong function of galaxy mass. While h844537 is so low mass that it has no identified clusters,\footnote{Other than the galaxy itself. h844537 has a monolithic, cluster-like stellar morphology that formed in a single starburst event. With a stellar mass of $10^{5.0}$\msun and a stellar half-mass radius of $5.2\,\rm{pc}$ it likely represents the progenitor of a $z=0$ ultra-faint dwarf galaxy, or possibly even a proto-globular cluster.} the other halos at $z=5.5$ (h219612 through h539722) have 2763, 1005, 427, and 1359 star clusters, respectively. Their mass function is steeply declining, and low-mass clusters are substantially more abundant than high-mass clusters. The peak of the mass function occurs at \mbox{$\sim 160$\msun}. We focus our analysis on the range of star cluster masses shown here, $\sim 10^2 - 10^5$\msun, as these are both the most abundant and most important in the majority of our galaxy sample. More massive star clusters with $M_\star \gtrsim 10^{5}$\msun also exist, particularly in our high-mass halos, and we leave their possible role as high-z progenitors of present day globular clusters \citep{kimm16,sameie23} for future work.

Our effective resolution is indicated by the short vertical line at the top left: this marks twenty times the baryon mass resolution, i.e. the minimum number of stars for \textsc{Subfind} to identify and characterize a star cluster. This is $\sim 60$\msun at L16, although discrete IMF sampling complicates the interpretation: star clusters could exist with twenty stars but have substantially less, or more, than this total mass. For twenty random star particles, for the VESTRAL L16 IMF and 3\msun individual-population split, the mean (median) expected cluster mass is 79\msun (70\msun). This is $\sim 2$x lower than the peak of the mass function; the turnover towards lower masses likely reflects the numerical resolution limit rather than a physical outcome (Figure \ref{fig_mass_convergence} shows the numerical resolution convergence of the star cluster mass function).

The dashed black line shows a slope of \mbox{$\rm{d}N/\rm{d}M \propto M^{-2}$}, that is a reasonably good characterization of our mass function. A power-law slope of $-2$ is a common feature of many `scale-free' astrophysical phenomena, particularly in the context of gravitational collapse, from dark matter halos to individual stars \citep{guszejnov18}. It implies that most of the clusters have low masses, and that there is a constant contribution i.e. stellar mass per dex. Observations generally find similar results in the local Universe. For instance, PHANGS-HST infers a slope of $-1.9$ that is largely universal with respect to host galaxy properties \citep{chandar26}. A similar shape of the star cluster mass function can be recovered by semi-analytic models that treat halo-dependent star formation efficiency and radiative feedback \citep{ishiyama25}, although the results are sensitive to these details \citep{mestichelli26}. Finally, cosmological models hint that this slope may be non-universal and depend on star formation efficiency and even temporal distance from a recent starburst \citep{garcia23}.

\begin{figure*}
\centering
\includegraphics[angle=0,width=0.49\textwidth]{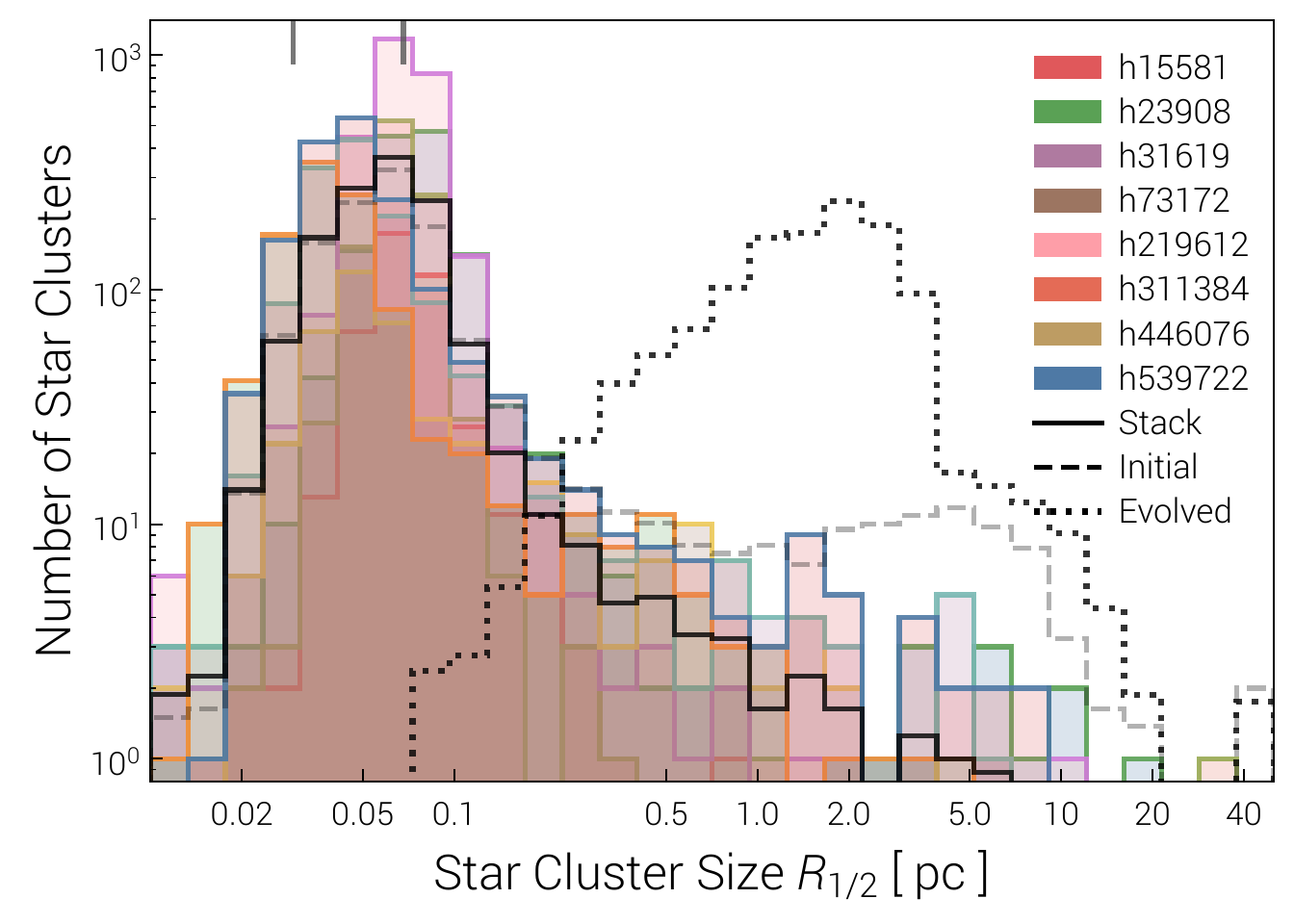}
\includegraphics[angle=0,width=0.49\textwidth]{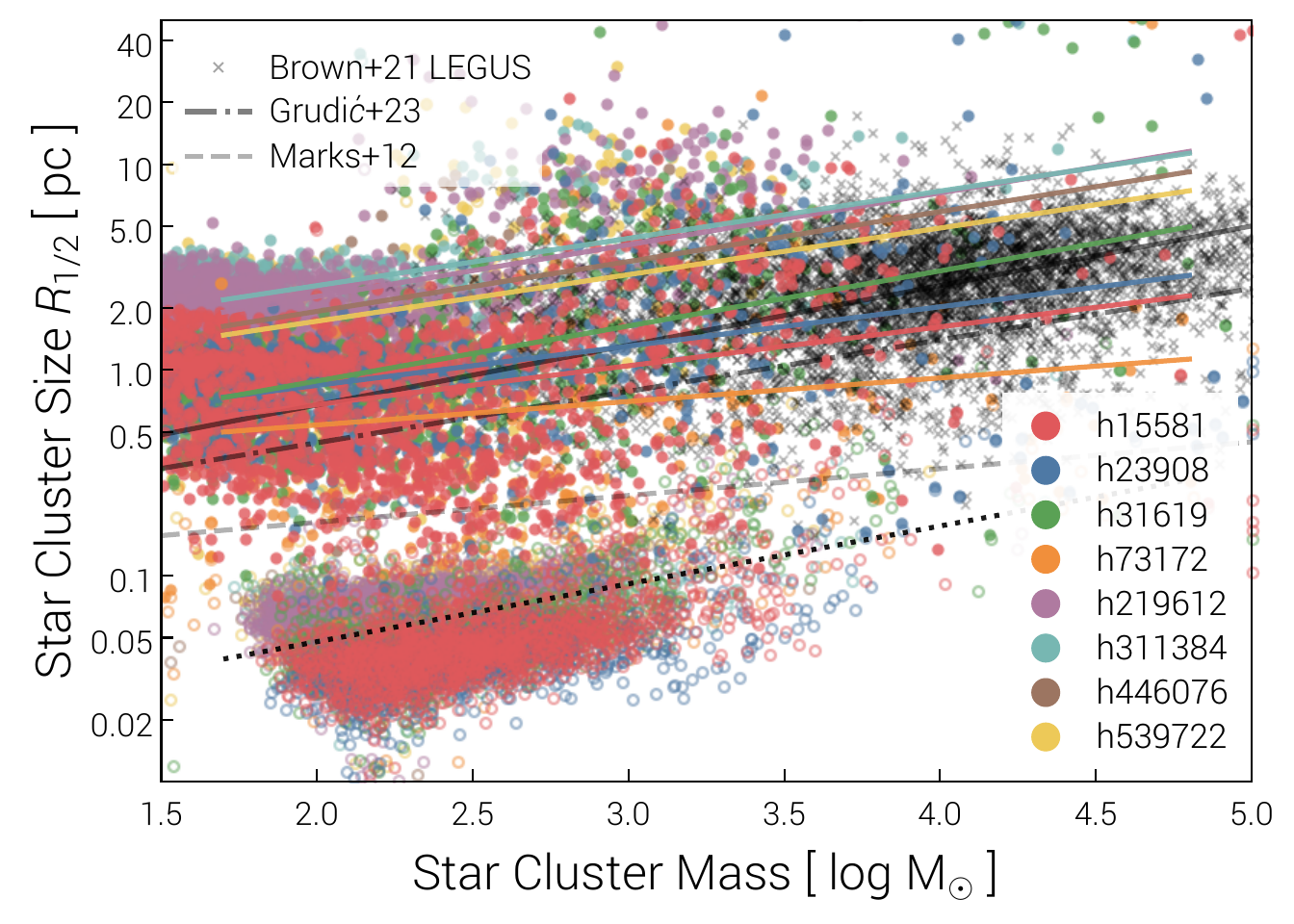}
\caption{ Star cluster size demographics in VESTRAL: size distribution (left) and size-mass relation (right). We show the clusters from each galaxy in our sample (filled colored histograms or colored points), as well as the stacked mean result (solid black). On the size distribution we also show the initial sizes of clusters, traced back in time to their formation (gray dashed), as well as the expected sizes after evolving by the simple dynamical model (dotted black). On the size-mass relation we show the intrinsic simulation results as the open circles (best-fit trend in the dotted black line), and the dynamically evolved expectations as filled circles (best-fit trends for each halo in the solid colored lines). Comparisons are made to LEGUS observations \protect\citep[small crosses;][]{brown21} at $z \sim 0$, the empirical modeling of \citet{marks12}, as well as FIRE simulation-based model applied to Milky Way conditions \citep{grudic23}. All show similar, shallow slopes, indicating little dependence of size on mass, with various differences in normalization.
 \label{fig_clusters_sizes}}
\end{figure*}

Figure \ref{fig_clusters_massfunc} also gives a first look at the evolution of the VESTRAL star cluster population in time. We track each cluster back to its formation time, and show the distribution of initial masses (gray dashed line). Note that if a cluster is entirely disrupted, and does not exist at the end of the simulation, it will not be present in this analysis. The initial and final mass functions differ in shape, where the former is shallower and has more massive clusters. This demonstrates that mass loss occurs, for a variety of reasons, including due to stellar evolution or the dynamical loss of stars due to tidal disruption, for instance. Collisions between star clusters, and between star clusters and dense gas clouds, can also cause rapid energy injection and expansion \citep{gieles06}. These effects are present to some degree in VESTRAL, despite the use of softened gravitational dynamics \citep[see][]{lahen23}.

However, it is clear that their importance is underestimated. The black dotted line shows the result of evolving each star cluster mass, from its formation, according to the simple model of Section \ref{subsec_model}. The impact is extreme: the mass function peak shifts off the panel towards lower masses, and the high-mass population is substantially depleted. Because the relaxation time of the low-mass clusters is only $\sim 100\,$Myr, or even shorter, we expect that in reality they would be entirely disrupted, with their members being dissolved into the field star population \citep{spitzer58b}. Similarly, high mass clusters should experience substantial mass loss, far beyond the few tens of percent level effect that we see directly in VESTRAL \citep{rastello21}. It is clear that we can study the formation and initial properties of star clusters in detail, but not their fate. We further discuss the importance of collisional dynamics and long-term evolution below.

Figure \ref{fig_clusters_sizes} shows the size distributions (left) and size-mass relation (right) of star clusters. In both cases, colored markers and histograms show individual halos. For the size distribution, we also show the average across halos (black solid), as well as the initial size distribution (dashed) and the final size distribution expected from the simple evolutionary model (Section \ref{subsec_model}, dotted black). The sizes of star clusters in VESTRAL range from \mbox{$\sim 0.01$\,pc} to $\sim 20$\,pc, with a peak at $\sim 0.05$\,. They are the lowest mass clusters that form, and their sizes are related to the numerical resolution of the simulation. In particular, the two vertical lines at the top show the gravitational softening length of the stars at $z=5.5$ as well as $z=14$, where they characteristically start to form. This range brackets the lower limit of cluster sizes seen, indicating that our softening sets an effective size floor.

Compared to their initial sizes at formation (dashed gray line), we see that small clusters evolve negligibly, as discussed above, while large clusters undergo significant evolution. More extended clusters are more susceptible to effects such as tidal stripping and impulsive encounters, which are examples of dynamical effects that are directly captured in VESTRAL. Visually, we also see instances of both leading and trailing tidal tails attached to clusters, as well as stellar streams from fully disrupted clusters, indicative of strong tidal stripping. It is clear that the most extended star clusters with larger $\sim 5-20$\,pc sizes cannot retain their less bound i.e. outer components. Simultaneously, the simple evolutionary model (dotted black line) suggests that all of the very small, compact clusters should puff up by a factor of roughly ten in size, and that the actual peak of the evolved size distribution should be closer to $\sim 2$\,pc. This evolved size distribution has extended tails towards small $\sim 0.1$\,pc as well as large $\sim 10$\,pc sizes.

The size-mass plane of Figure \ref{fig_clusters_sizes} (right panel) shows both the intrinsic properties of clusters in VESTRAL (open circles) as well as the dynamically evolved expectations (filled circles, with best-fit lines). We compare the size-mass relation to the LEGUS catalog \citep[individual crosses;][]{brown21}, as well as their global fit to the cluster size-mass relation when including local Milky Way open clusters down to $\sim 10$\msun \citep{kharchenko13}. The resulting best-fit $R_{\rm cl} = 2.57 \,\rm{pc} \,(M_{\rm cl} / 10^4 \rm{M}_\odot)^{0.29}$ has a slope remarkably similar to ours, while the normalization is shifted. We also compare to the star cluster size-mass relation $R_{\rm cl} = 1.4 \,\rm{pc} \,(M_{\rm cl} / 10^4 \rm{M}_\odot)^{0.25}$ from a simulation-based model applied to Milky Way-like, low redshift conditions \citep{grudic23}. We also compare to the relation $R_{\rm cl} = 0.1 \,\rm{pc}\, (M_{\rm cl} / \rm{M}_\odot)^{0.13}$ of \citet{marks12} from inverse dynamical population synthesis of binaries. Originally derived for monolithic embedded clusters, this relation is also applied to sub-clusters in hierarchical associations. These relations differ primarily in normalization, and have similar slopes, although observational selection effects and incompleteness are significant at the low-mass end \citep{tang26}. This slope is roughly consistent with our simulation results as well.

\begin{figure*}
\centering
\includegraphics[angle=0,width=1.0\textwidth]{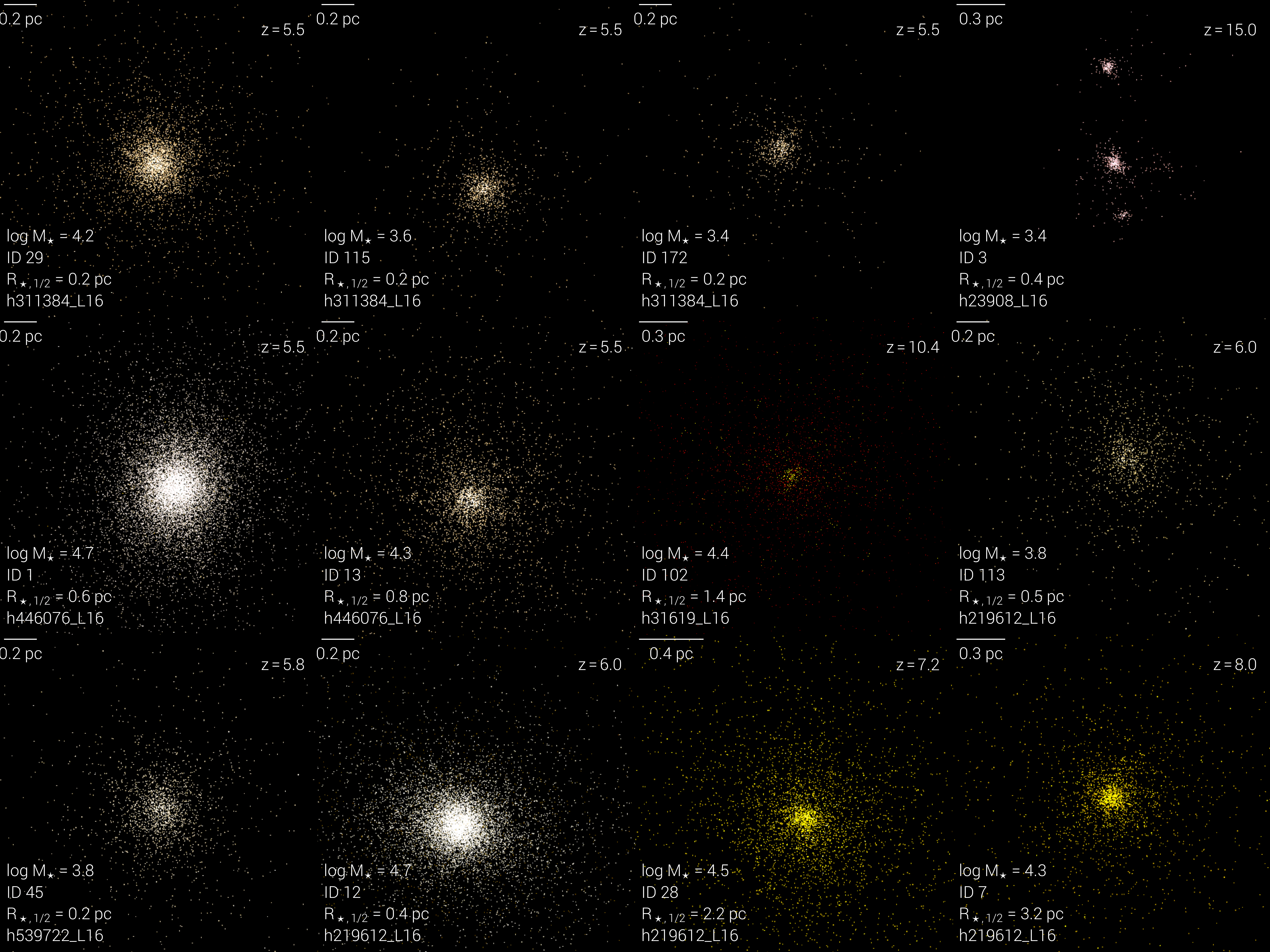}
\caption{ Gallery of stellar clusters in VESTRAL. All are shown in mock stellar light maps that are 2\,pc across. Diversity in color therefore reflects a combination of different stellar ages and metallicities, meant qualitatively only. Clusters are taken from various galaxies at various redshifts: the parent simulation, redshift, subhalo ID, cluster stellar mass, and cluster stellar half-mass radius are indicated in each panel. For a given mass, star clusters can be either compact or extended. The upper right panel shows a case of star cluster mergers within a $z=15$ galaxy.
 \label{fig_gallery}}
\end{figure*}

Strong evolution is needed to bring the simulated star clusters into the size regime observed. In general, it is thought that young star clusters indeed form with ultra-small sizes of $\lesssim 0.1-0.3$\,pc and then undergo subsequent size expansion, by factors of $\sim 10-20$, to reach observed sizes \citep{arcasedda24}. However, it is not entirely clear from idealized N-body simulations if dynamical effects alone are sufficient to reach this level of size expansion \citep{banerjee17}, or if mass loss due to stellar evolution and/or rapid gas expulsion during the formation process are key ingredients \citep{pfalzner13}. As we discuss below, obtaining accurate size evolution for the star clusters within our hydrodynamical simulations would require resolving internal dynamics \citep{lahen25}.

\subsection{Star Cluster Structure}

To get a sense of the internal structure of clusters and their diversity, Figure \ref{fig_gallery} shows a gallery of images of star clusters in VESTRAL. We select twelve at random, across a variety of sizes, masses, host halos, and redshifts. Each stamp is 2\,pc across. The highest mass examples (IDs 1, 12, 13, 29) with $\log( M_\star / \rm{M}_\odot) \sim 4.3 - 4.7$ span compact $\sim 0.6$\,pc to more extended $\sim 2.2$\,pc sizes, indicating non-negligible variation of size at fixed mass. The last of these four is particularly extended, likely due to a unique formation process and/or interactions along its orbit within its host galaxy. Even more extended clusters e.g. ID 90 at $\sim 2.5$\,pc and ID 7 at $\sim 3.2$\,pc can be found, also at lower mass. In general, some star clusters have prominent, compact cores while others have substantially less centrally concentrated stellar densities. Some of this variation reflects cluster age and accumulated evolutionary effects. As we discuss below, evolution in both size and mass can sometimes be significant.

The hierarchical assembly of clusters from sub-clusters is thought to affect their dynamical evolution \citep{aarseth72} as well as the occurrence of stellar collisions and so the formation of intermediate mass black holes \citep{rantala24,polak24b}. As seen in the upper right panel, VESTRAL shows instances of hierarchical assembly occurring naturally in the cosmological context. In a companion work we explore the role of these mergers in the formation of high-mass nuclear star clusters (\textcolor{blue}{Pillepich et al. in prep}), but in general defer a detailed look at hierarchical assembly of star clusters to future work.

\begin{figure*}
\centering
\includegraphics[angle=0,width=0.8\textwidth]{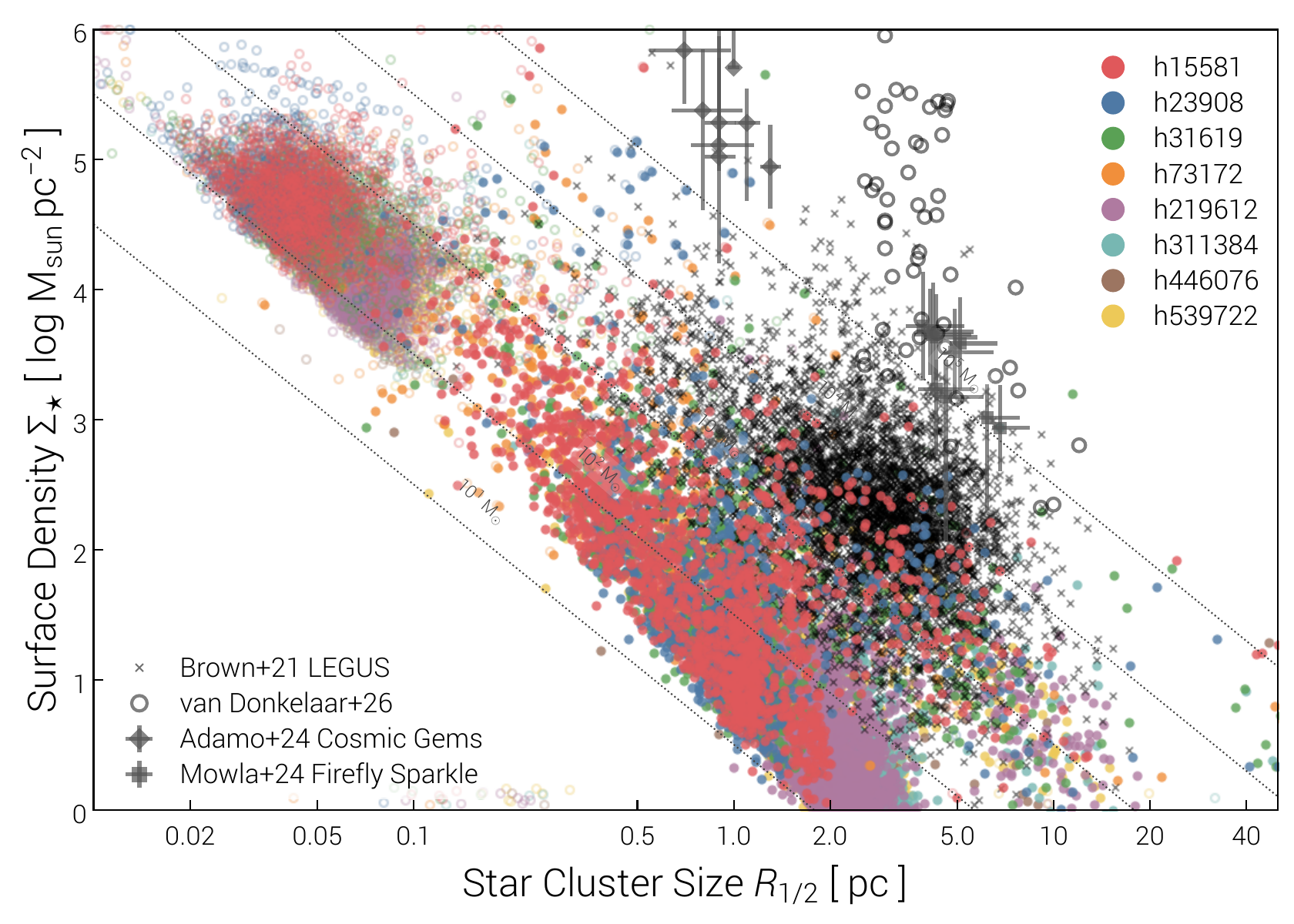}
\includegraphics[angle=0,width=0.47\textwidth]{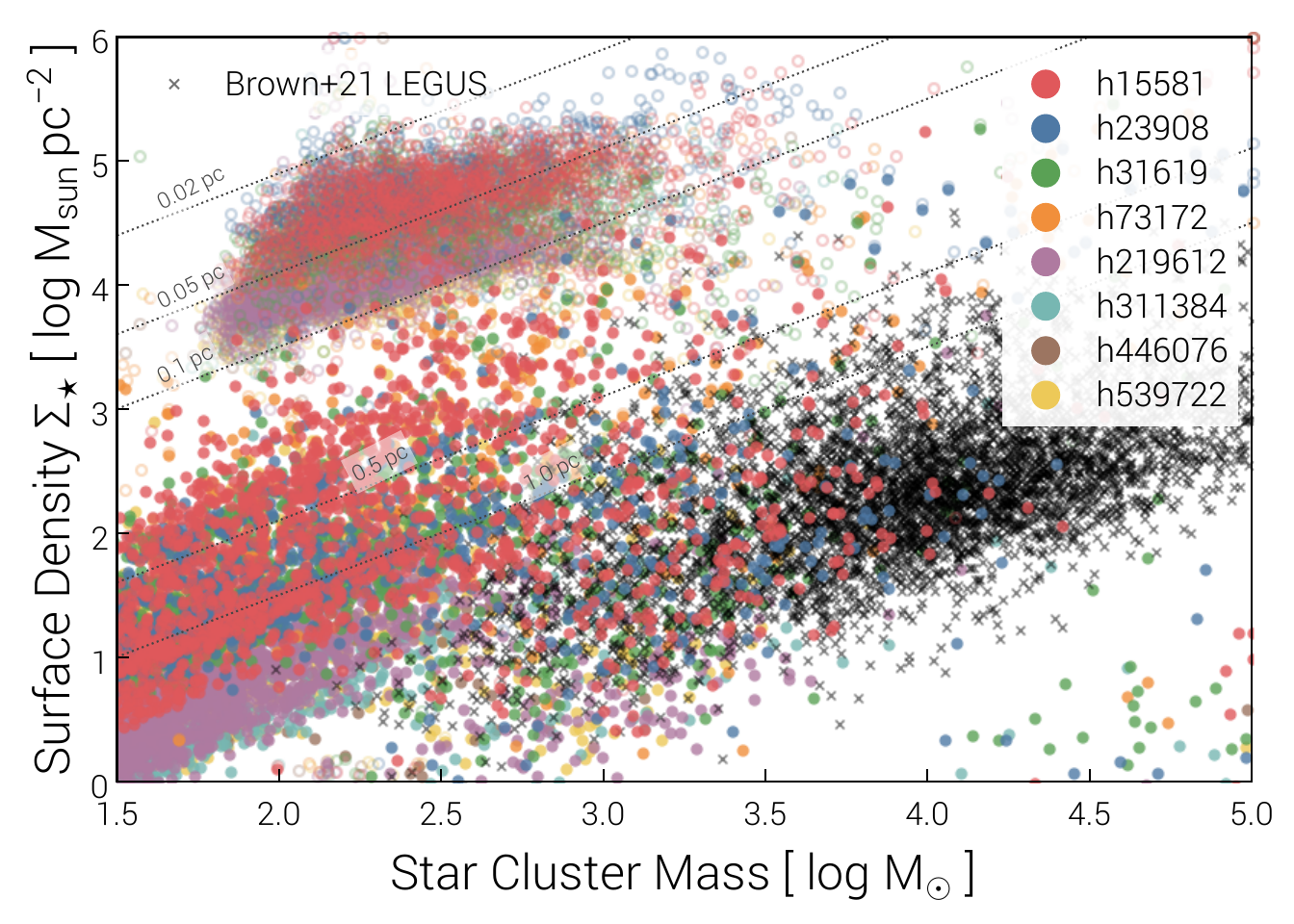}
\includegraphics[angle=0,width=0.47\textwidth]{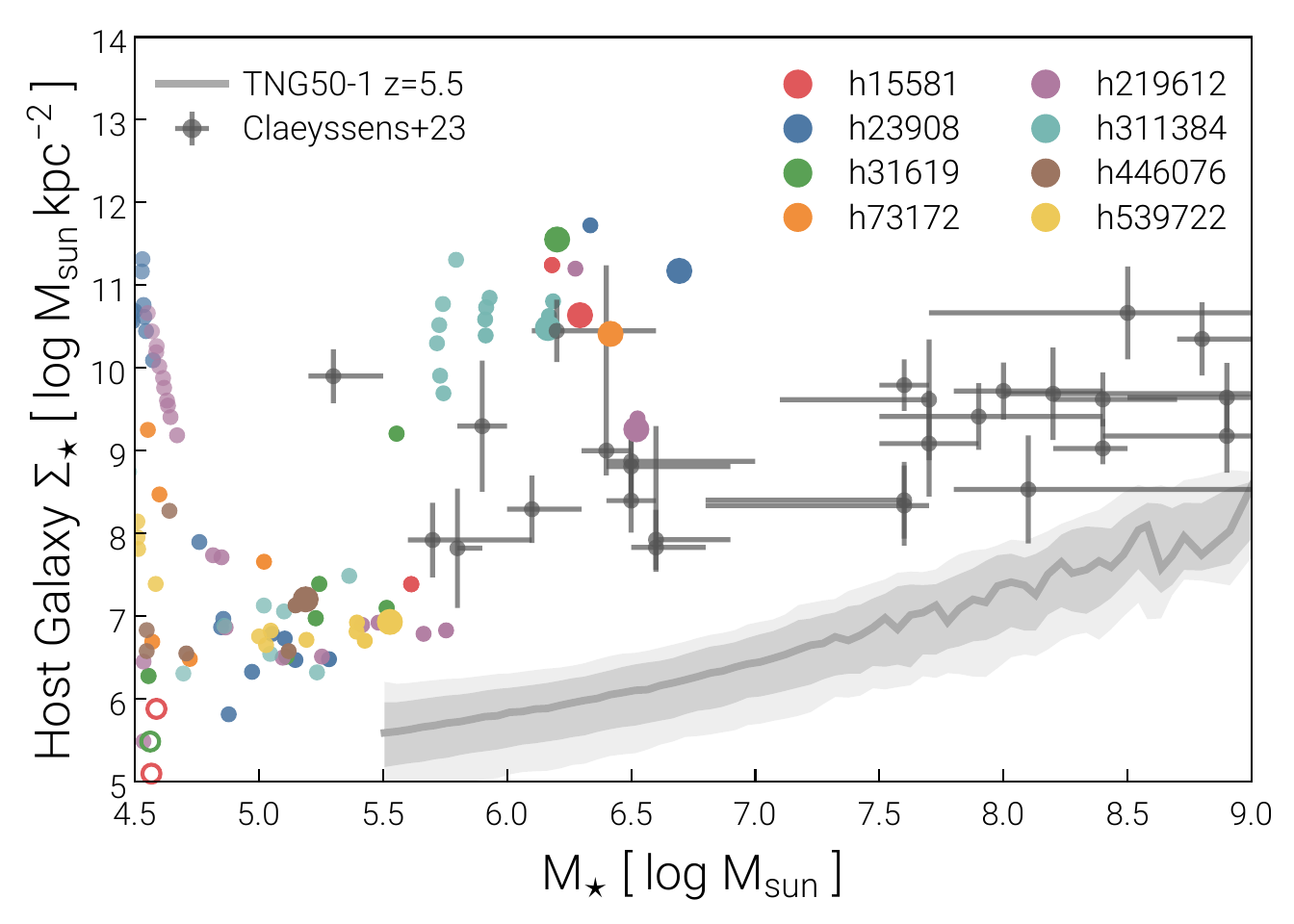}
\caption{ The stellar surface density of VESTRAL star clusters versus their size (main panel) and mass (lower left). We also show the stellar surface densities of the host galaxies themselves (lower right), with $\rm{M_\odot / kpc^2}$ rather than $\rm{M_\odot / pc^2}$ units. In all cases, $\Sigma_\star = M_\star / (2 \pi r_{\rm 1/2,\star}^2)$ where $M_\star$ is the total (subhalo) stellar mass, and $r_{\rm 1/2,\star}$ is the 3D stellar half-mass radius. We compare to local observations of star clusters \citep{brown21}, recent high-redshift JWST observations of star clusters and/or compact galaxies \citep{claeyssens23,adamo24,mowla24}, as well as other hydrodynamical simulations of high-redshift star cluster formation \citep{vandonkelaar26}.
 \label{fig_surfdens}}
\end{figure*}

Figure \ref{fig_surfdens} evaluates star cluster structure in terms of stellar surface density $\Sigma_\star$. The main panel shows the $\Sigma_\star - \rm{size}$ relation of clusters, and as before we include the intrinsic simulation results (fainter, open circles, colored according to host halos), as well as the expectations after dynamical evolution (filled circles). Due to the combination of high mass and small size, VESTRAL itself hosts clusters that are extremely compact, with stellar surface densities of \mbox{$\Sigma_\star \simeq 10^{3.5 - 6} \, \rm{M}_\odot \, \rm{pc}^{-2}$}. These values are, interestingly, in the regime of recent high-redshift JWST inferences of star clusters. In particular, we show the lensed Cosmic Gems system at $z \sim 9.6$ that hosts five clusters \citep{adamo24}. While their lensing corrected sizes are of order one parsec, these are thought to have masses of $\sim 10^6$\msun, making them much more massive than the star clusters we are generally considering here. The Firefly Sparkle system at $z \sim 8.3$ similarly hosts ten high-mass clusters that collectively make up roughly half of the total galaxy stellar mass \citep{mowla24}. In both cases, it is also possible that, even with strong lensing, such high-redshift clusters could be blends of numerous smaller, unresolved clusters \citep{claeyssens26}.

After applying the simple dynamical evolution model, however, mass loss and size expansion together drive the typical $\Sigma_\star$ of VESTRAL clusters to much smaller values, of order $\sim 1-100 \, \rm{M}_\odot \, \rm{pc}^{-2}$. These values are more typical of the local LEGUS sample \citep[small black crosses;][]{brown21}. The size dichotomy seen earlier results in two somewhat distinct groupings here: the bulk of the population sits at sizes near $\sim 2$\,pc, while a sub-dominant fraction of much more extended clusters have sizes $\sim 5-20$\,pc. In the tails of the distribution we also see, even in the dynamically evolved predictions, some clusters that remain ultra-dense with $\Sigma_\star \gtrsim 10^{3-4} \, \rm{M}_\odot \, \rm{pc}^{-2}$. Future work can identify the distinct formation and/or evolution channels that result in these different sub-populations.

Figure \ref{fig_surfdens} also shows stellar surface density $\Sigma_\star$ as a function of star cluster mass (lower left panel). In this case, diagonal lines indicate where clusters of a given constant size lie in this plane. The evolved cluster properties (filled circles) occupy the region naturally extending from the local LEGUS observations towards lower cluster masses, where completeness in the data drops. However, it is unlikely that star clusters in $z \gtrsim 6$ galaxies should have sizes or densities similar to those of clusters in the local Universe. In contrast, the intrinsic VESTRAL star clusters (open circles) are much denser due primarily to their smaller sizes. These are more comparable to inferences from lensed JWST systems at $z \sim 6-10$, but are too compact in the simulations due to numerical effects.

Finally, Figure \ref{fig_surfdens} gives some context for the stellar densities of star cluster systems by showing the stellar surface densities of the VESTRAL host galaxies themselves (lower right panel). Here, large circles denote the properties of the target galaxy from each simulation, at its final available redshift. These are accompanied by a series of smaller markers that show the time evolution of the main progenitor of this galaxy, each $\Delta z = 0.2$ back to $z=10$. We plot $\Sigma_\star$ of the galaxies as a function of galaxy stellar mass, and provide the population level median relation from TNG50 for reference \citep[gray line with percentile bands;][]{nelson19b}. We also include observations of the stellar `clumps' in the lensing cluster field SMACS0723, restricting to $z > 5$ \citep[up to $z=8.5$;][]{claeyssens23}. Given their stellar masses, these could be considered galaxies rather than clusters, and this ambiguity reflects a fundamental fuzziness in the separation between these two classes of objects at high-redshift. In fact, our lowest mass galaxy h844537 has characteristics similar to star clusters, e.g. in its mass, size, and density, but is the central galaxy of its own (low-mass) dark matter halo. Many dwarf galaxies in the early Universe, including the progenitors of ultra-faint and ultra-compact dwarfs at $z \sim 0$, may have some properties similar to star clusters \citep{gutcke24,rey25,deng26}.

\begin{figure}
\centering
\includegraphics[angle=0,width=0.47\textwidth]{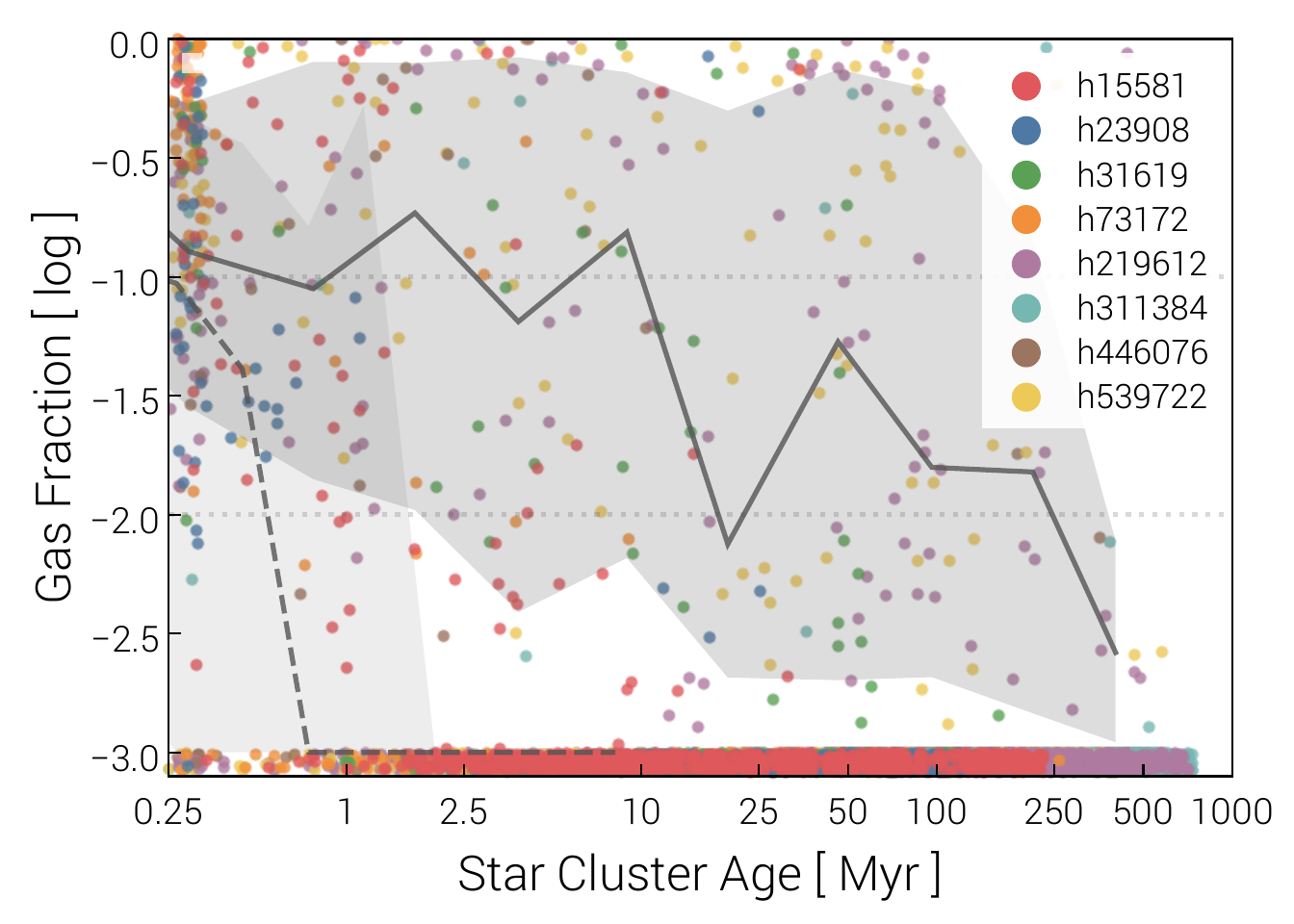}
\caption{ Gas fraction in VESTRAL stellar clusters as a function of their age. We define $f_{\rm gas} = M_{\rm gas} / (M_{\rm gas} + M_\star)$ where $M_{\rm gas}$ includes all gas within a 3D spherical aperture of twice the stellar half mass radius, even if it is not gravitationally bound to the cluster according to Subfind, and $M_\star$ is the stellar mass within the same radius. Gas fractions below $10^{-3}$ are placed at the bottom of the panel for visibility. The solid gray line shows the running median relation, including only clusters with non-zero gas mass, and the associated band shows the 16-84 percentile scatter. The dashed line shows the same trend, but including all clusters. In this panel we superimpose the cluster populations from each halo at multiple redshifts to fill out the $f_{\rm gas}-t_{\rm age}$ plane, i.e. the same cluster will appear multiple times along its evolutionary track.
 \label{fig_fgas}}
\end{figure}

\subsection{Gas Content of Star Clusters}

The properties of star clusters are established by their formation process and the structure of the collapsing gas that they form out of. In particular, the amount of gas converted into stars, and the time-scale over which remaining gas is removed from the cluster, directly establishes the gravitational boundedness of the newly formed cluster \citep{hills80,li19}.

Figure \ref{fig_fgas} shows the gas fraction in clusters as a function of their age. Here, gas fraction is defined as gas mass normalized by total baryon mass, where both are measured within a spherical aperture of twice the (cluster) stellar half mass radius, regardless of the gravitational boundedness i.e. \textsc{Subfind} membership of that material. The time-frame of interest is shortly after formation, and our snapshot spacing of $\sim 2-4$\,Myr makes it difficult to catch clusters with extremely small ages. To increase statistics at young ages, we therefore combine clusters across multiple redshifts, unlike other analyses that usually show only the cluster population at the final redshift of each simulation.

The vast majority of star clusters are gas free.\footnote{For reference, across the population and according to \textsc{Subfind}, 99.3\% of clusters we consider are gas free, and 98.9\% are dark matter free.} The dashed gray line shows the running median $f_{\rm gas}$ of all clusters, and this drops below the $f_{\rm gas} < 10$\% level of the `embedded phase' on $< 1$\,Myr time-scales. A small fraction of clusters manage to retain gas longer, and the solid gray line shows the running median of clusters with $f_{\rm gas} > 0$. This also declines slowly over time and drops below $1$\% after a few 10s of Myr. If we consider the VESTRAL star cluster population as a whole, we conclude that they have rapid, near-instantaneous gas exhaustion and/or expulsion \citep{dinnbier20,farias24}. As we show below, this corresponds to small age spreads in the member stars, due to conversion of high-density gas into stars on near free-fall timescales.

\begin{figure*}
\centering
\includegraphics[angle=0,width=0.49\textwidth]{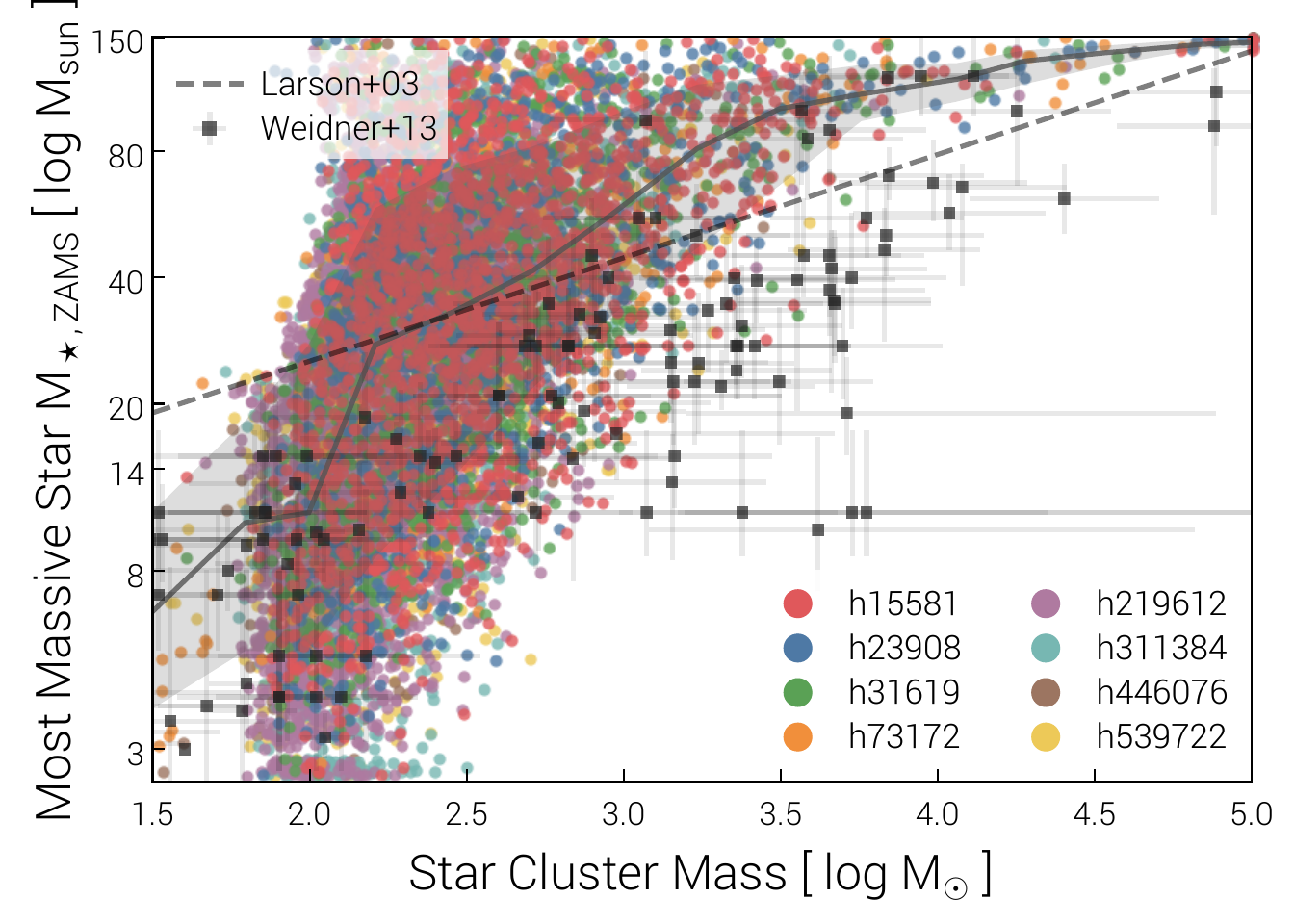}
\includegraphics[angle=0,width=0.48\textwidth]{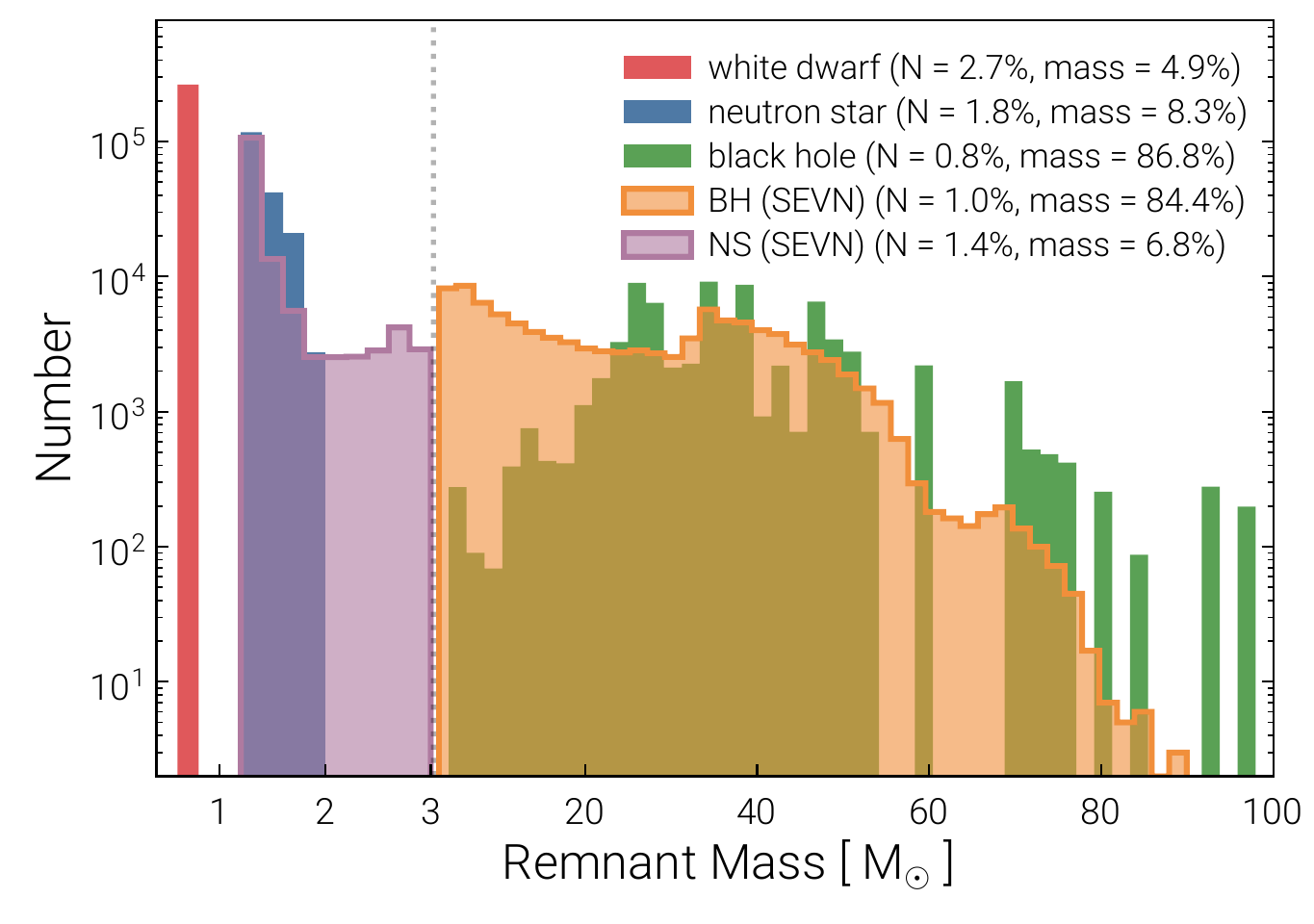}
\caption{ Constituent stars in the VESTRAL stellar clusters. \textbf{Left:} Initial mass of the most massive star, as a function of cluster mass. Colored points show individual simulated clusters, and the solid gray line with percentile band shows the median relation. For reference we compare to $z=0$ observational results for low-mass clusters \protect\citep{larson03,weidner13}. \textbf{Right:} Mass function of stellar remnants, stacking across all galaxies. We separately show white dwarfs (red), neutron stars (blue), and black holes (green). For comparison, orange and purple histograms show the BH and NS mass functions obtained using SEVN models in place of the PARSEC v2 remnant tables (see text). The legend entries give two percentages: the fraction of the total number of stars plus stellar remnants of this type, and the mass fraction of stellar remnants of this type. While WDs dominate by number, BHs represent the largest component by mass. Note the mass axis is split into two distinct linear ranges with different scales: from $[0.5-3]$\msun, and from $[3-100]$\msun. 
 \label{fig_members}}
\end{figure*}

\subsection{Massive Stars and Stellar Remnants}

The stars that do form within clusters encode the physics of cluster formation and the subsequent evolution of their member stars. The individual star modeling of VESTRAL lets us directly access this information. Figure \ref{fig_members} considers the correlation between the most massive star in a cluster and cluster mass (left panel). Each massive star is indicated by its initial (ZAMS) mass. We recover the well-known positive trend, that more massive clusters can host more massive stars \citep{elmegreen00,weidner06,hirai21}, although there is no a priori reason to believe that the high-redshift relation should be the same as in the local Universe. Overall, the trend reflects the stochastic sampling of the IMF together with the local star formation environments of the collapsing gas clouds \citep{lahen23}, potentially convolved with numerical details of the IMF sampling procedure \citep{deng26}. A positive correlation is essentially guaranteed due to our IMF sampling method, and the slope arises from our stochastic sampling, without explicitly enforcing this by construction \citep[as in][]{deng26}, and without limiting the maximum IMF sampling radius \citep[as in][]{lahen23}, two choices we avoid \citep[see discussion in][]{smith26}.

For comparison, we show the observed scaling relation $M_{\rm star,max} \sim 1.2 M_{\rm cl}^{0.45}$ at $z=0$ \citep{larson03}, as well as observations of young clusters with ages $< 3$\,Myr \citep{weidner13}, noting that both samples differ substantially from our high-redshift galaxies. Those data suggest somewhat shallower trends and e.g. an inability to populate the high-mass end of the IMF at $M_{\rm \star,max} > 80$\msun for the cluster mass range shown here. However, metallicity plays a role and low-metallicity environments may facilitate the formation of high-mass stars \citep[e.g. in 30 Doradus;][]{crowther10}. In the high density environments of $z \gtrsim 6$ star cluster formation, clusters that can host one or more $\sim 80$\msun stars enter the regime of pair-instability supernovae, depending on their metallicity \citep{costa25}. Clusters with total stellar masses of $\sim 1000$\msun and higher host such a massive star in the median, and are occasionally populated by stars up to our maximum $150$\msun \citep{nelson27a}.

The right panel of Figure \ref{fig_members} displays the mass functions for the population of stellar remnants: white dwarfs (red), neutron stars (blue), and black holes (green). These mass functions represent the convolution of our adopted stellar evolutionary models together with the joint, spatially resolved star formation activity and metal enrichment histories. In particular, the PARSEC v2 models provide the type of supernova and end of life fate for all stars with $\rm{M_{ZAMS}} > 14$\msun \citep{nguyen22,costa25}. For these massive stars, we take the ZAMS and metallicity-dependent outcomes that can be core-collapse SN (CCSNe) producing NS with variable masses, failed SN producing BHs, pulsational pair-instability SN producing BHs, and pair-instability SN leaving no remnant. For $8 \,\rm{M}_\odot < \rm{M_{ZAMS}} < 14$\msun we assume all stars end as CCSNe with NS remnants, with a constant mass of $1.4$\msun, while for $\rm{M_{ZAMS}} < 8$\msun we have no supernovae, resulting in WD remnants with constant mass of $0.6$\msun (i.e. only for visualization purposes). Individually tracked stars with $\rm{M_{\rm ZAMS}} > 3$\msun can die, after exceeding their lifetimes, as can stars in our low-mass population star particles.

The PARSEC remnants are self-consistent with the VESTRAL simulations themselves, for instance in terms of the ratio between ejecta and remnant mass. However, these outcomes are sensitive to the adopted stellar evolution and remnant physics. We therefore also show the neutron star and black hole mass functions obtained via the SEVN population synthesis code \citep{spera19,mapelli20,iorio23}. SEVN differs from the fiducial PARSEC v2 setup in several ways that are important for the BH population \citep{spera15}, most notably with different remnant and supernova prescriptions \citep[e.g. the delayed core-collapse model of][]{fryer12}. SEVN assigns a continuous range of NS and BH masses, with the NS--BH boundary at $\sim 3$\msun, while PARSEC gives a narrower range of NS masses and a more abrupt transition from core-collapse SN to failed SN outcomes. The overall budgets are largely the same, with similar fractions of remnant types, in terms of both number and mass.

However, the two models show markedly different BH mass functions. SEVN predicts many more BHs at the low-mass end $\lesssim 20$\,\msun, and fewer very massive BHs $\gtrsim 60$\,\msun. In particular, the mass function has a peak at $\sim 5$\msun, as well as a secondary peak at $\sim 35$\msun, followed by a sharp decline at $\sim 55$\msun, and then a small tail extending to $\sim 85$\msun. The distribution is overall smoother and has features more akin to those inferred from LVK \citep[GWTC-5;][]{ligo26}. These, in turn, are similar to mass functions recently inferred from Gaia DR4, suggesting that the shape may be dominated by internal stellar physics more so than by binary evolution or mergers \citep{shariat27,vijaykumar27}. Overall, the combination of different model details in SEVN produces a BH mass function in better agreement with data. However, these observations probe binary mergers and Milky Way binaries at low redshift, and it is unclear if high-redshift galaxies, such as those in VESTRAL, should host similar BH populations or not.

\begin{figure*}
\centering
\includegraphics[angle=0,width=0.88\textwidth]{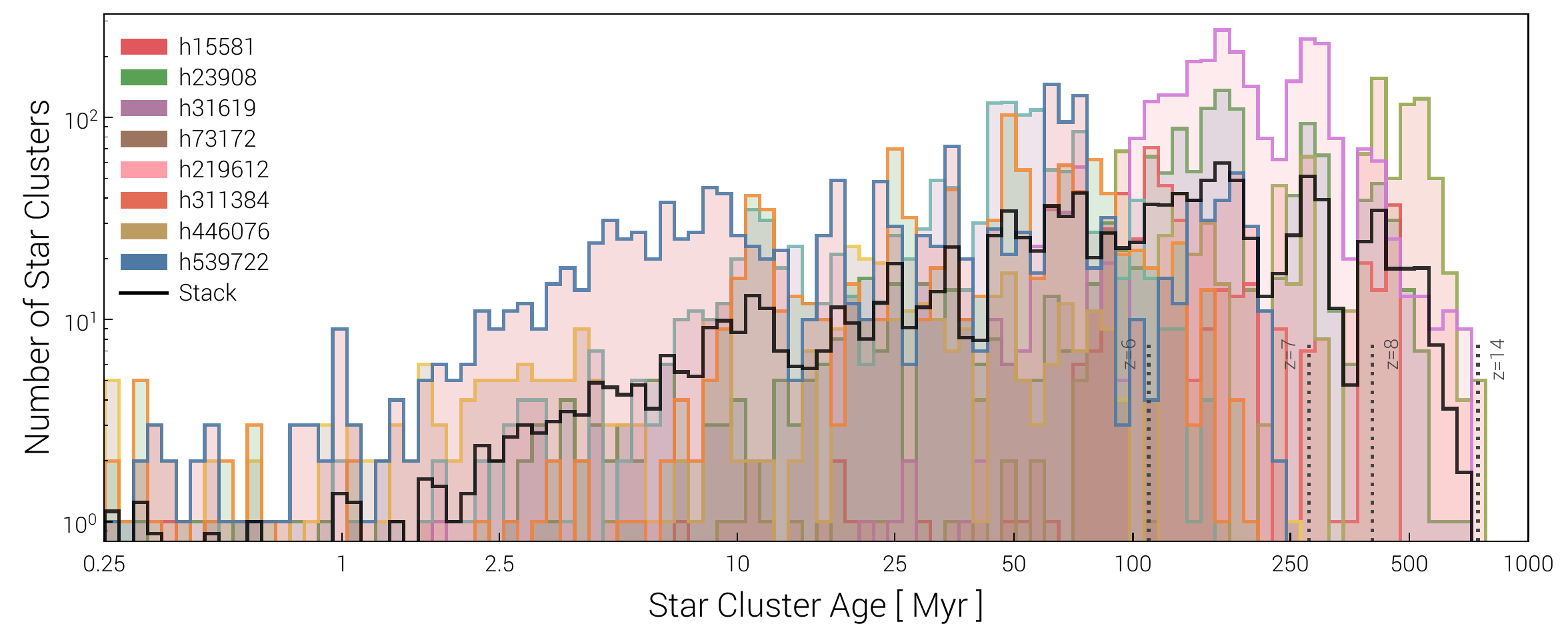}
\includegraphics[angle=0,width=0.49\textwidth]{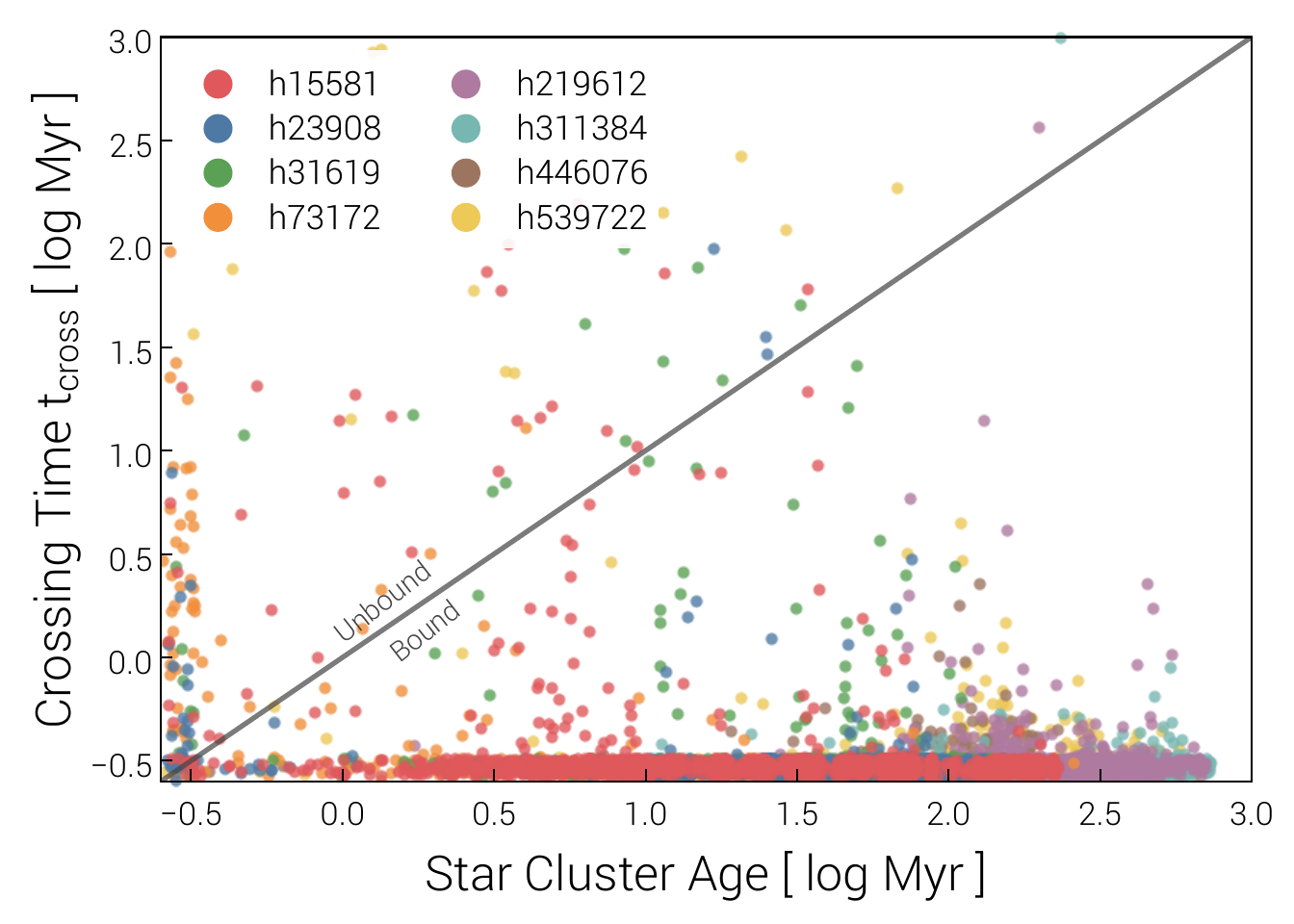}
\includegraphics[angle=0,width=0.49\textwidth]{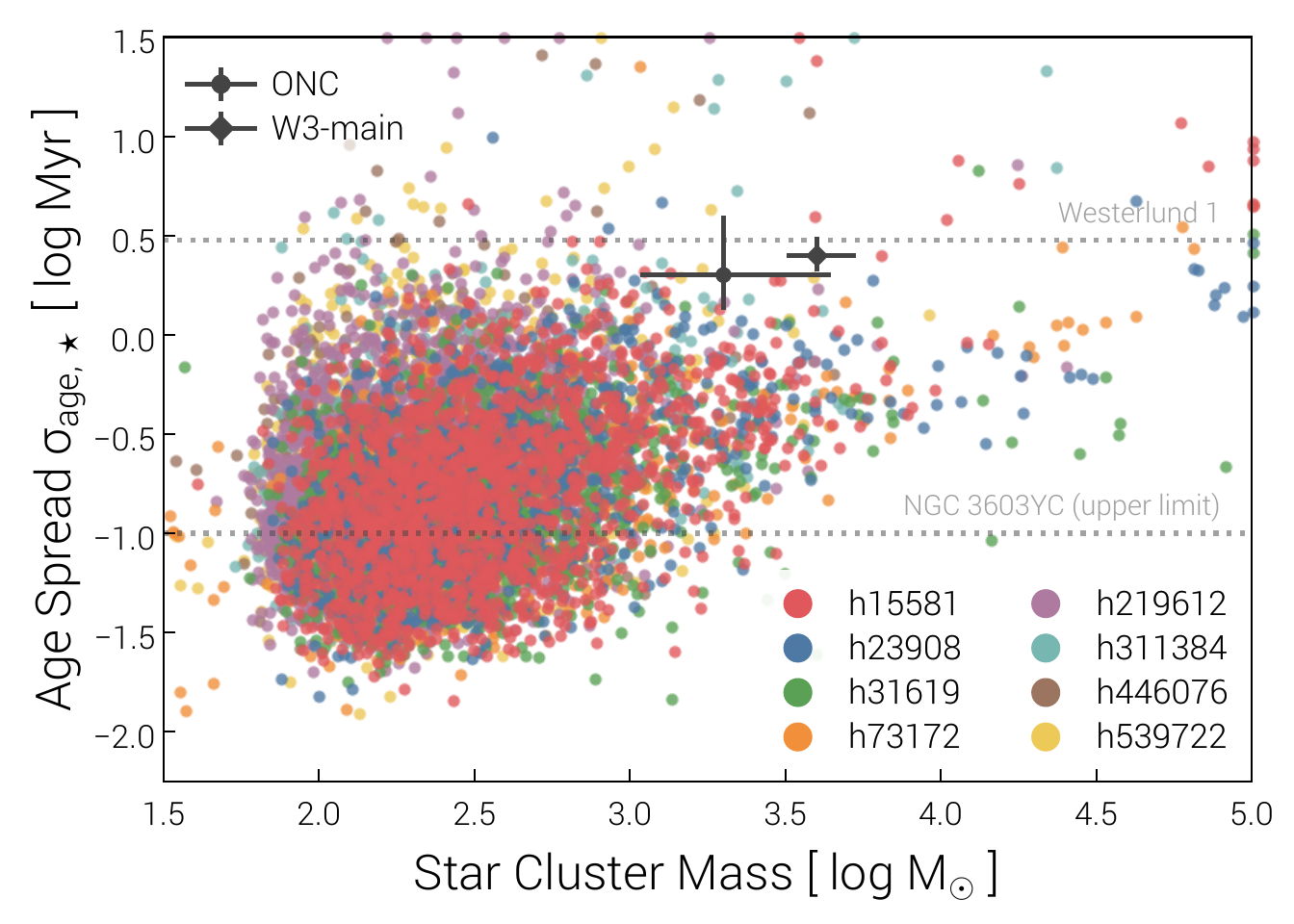}
\caption{ The ages and formation redshifts of VESTRAL star clusters. We show the distribution of star cluster ages (top), defined as the mean mass-weighted age of the member stars, indicating the time since four representative redshifts ($z=6, 7, 8, 14$) to $z=5.5$ with the vertical dotted lines. We also show the relationship between crossing time $t_{\rm cross} = 10 (R^3 / G M)^{1/2}$ and age (bottom left), where the 1-to-1 line demarcates one method of separating bound from unbound clusters, as noted. Finally, we show the $1 \sigma$ age spread of member stars (bottom right), with comparisons to local Universe inferences that range from $\lesssim 100$\,kyr for the core of NGC 3603 \protect\citep{kudryavtseva12}, to $\sim 2-3$\,Myr for ONC, W3-main, and as a rough upper limit for the more massive Westerlund 1 \protect\citep{longmore14}.
 \label{fig_ages}}
\end{figure*}

At early times, the stellar-remnant black hole populations of star clusters are particularly interesting. These compact stellar systems may facilitate the rapid, hierarchical growth of black hole seeds, and lead to the formation of intermediate mass black holes with $M_{\rm BH} \gtrsim 10^3$\msun \citep[IMBHs;][]{mapelli22}. This process may be driven by mergers of stellar origin black holes \citep{reinoso23,dicarlo21}, plus stellar collisions and the runaway formation and growth of very massive stars \citep[VMS;][]{rantala26}. The details are sensitive to stellar evolution and binarity in high-mass stars, as well as gas inflows and hydrodynamical interactions on small scales.\footnote{Note that we do not currently include natal kick velocities for neutron stars or black holes, that can be substantial and could unbind some fraction of these remnants from their birth clusters \citep{popov25}.} Next-generation gravitational-wave detectors, particularly the Einstein Telescope and LISA, will explore hierarchical black hole growth at high-redshift up to $z\sim100$ across a broad range of black hole masses \citep{davari26,mehta26}. Future work will connect the cosmologically motivated star cluster environments of VESTRAL to hierarchical IMBH formation pathways.

\subsection{Star Cluster Formation}

We now delve further into the formation of clusters, and how their formation process is related to their structural and physical properties. 

\subsubsection{Ages, boundedness and age spreads}

Figure \ref{fig_ages} shows demographics of star cluster ages, taken as the mass-weighted mean ages of the member stars of each cluster. The top panel shows the distribution of ages, from $\lesssim 1$\,Myr to $1$\,Gyr old. We consider all the galaxies at their final redshift, and show correspondingly the ages that star clusters would have if they had formed at $z=\{6, 7, 8, 14\}$.

This is essentially the star formation history of clusters, as a function of lookback time. We find that clusters form in bursts, and that the overall cluster formation rate (CFR) is highly variable in time. Periods of rapid cluster formation are visible as peaks, and each halo (colored histograms) shows a different number and timing of discrete peaks, with typically a few over the $\sim 700$\,Myr lifetimes of these systems. Periods of high CFR may be driven by external perturbations, such as mergers \citep{li22}, or due to internal dynamics, such as runaway collapse \citep{vazquezsemadeni17} or feedback-driven compression \citep{dale05,ma20}. We also see that the final cluster populations are not young i.e. recently formed, implying that disruption is sufficiently inefficient that the bulk of star clusters survive for cosmologically long time scales of $\sim 100$s of Myr.

The bottom left panel of Figure \ref{fig_ages} calculates the crossing time $t_{\rm cross} = 10 (R^3 / G M)^{1/2}$ for each cluster, plotted in comparison to their age. \citet{gieles11} propose that an association of stars is a cluster if its age exceeds $t_{\rm cross}$, i.e. it is bound, and we indicate this 1-to-1 boundary with the solid diagonal line. Due to their compact sizes, the VESTRAL clusters have short crossing times and are thus overwhelmingly bound by this metric. This is also somewhat by construction, as we identify clusters with Subfind, that specifically searches for gravitationally bound (sub)structures. Nonetheless, we do see a handful of clusters, spanning the full range of ages, above the diagonal line. This suggests that the \citet{gieles11} metric fails in these cases, and/or that these clusters tend to be less bound than the majority. Overall, the unbound fraction decreases with age. According to this definition, and across the full population, we find that star clusters with ages less than 0.5\,Myr have an unbound fraction of 0.28, and this decreases to 0.22 for all clusters with $t_{\rm age} < 1$\,Myr. If we exclude the youngest, then clusters with ages between $1-5$\,Myr have an unbound fraction of only 0.02, dropping to 0.01 for ages $1-10$\,Myr. For clusters older than 10\,Myr, the unbound fraction is zero. This establishes a relatively short time-scale of a few Myr for the dissolution of clusters to occur, and for all remaining clusters to be thereafter bound.

The bottom right panel of Figure \ref{fig_ages} shows the age spread, defined as the mass-weighted $1\sigma$ range of stellar ages of the member stars of each cluster. The bulk of our clusters form coevally, i.e. in near instantaneous episodes \citep[see][]{lada03}. Lower-mass clusters have age spreads as small as $\sim 25$\,kyr and with a median $\sigma_{\rm age,\star} \simeq 100$\,kyr. Age spread increases with cluster mass, as also commonly reported in both cosmological and idealized star cluster formation simulations \citep{li17b,ma20,lahen20}, rising in the median to $\sigma_{\rm age,\star} \simeq 1$\,Myr for $M_{\rm cl} \gtrsim 2000$\msun and reaching 3\,Myr only for $M_{\rm cl} \gtrsim 10^4$\msun. Outliers with large age spreads may represent clusters assembled from distinct progenitors via hierarchical mergers \citep{efremov98}, or incomplete gas ejection and long time-scale star formation, potentially corresponding to extended embedded phases \citep{knutas25}. These values are broadly consistent with observational inferences in the Milky Way and in the local Universe \citep[gray lines indicating upper limits, and black points with error bars;][]{longmore14}.

In the final stages of formation, our density threshold for star formation of $n_{\rm H} > 10^6\,\rm{cm}^{-3}$ (see Section \ref{sec_methods}) means that we have an unresolved phase of evolution. In general, we assume that the collapse process from gas to stars occurs instantly i.e. in one numerical timestep. In reality, this would include the time needed to collapse all the way to stellar densities, requiring at least $t_{\rm ff} \sim 10-50$\,kyr, in addition to any pre-main sequence evolution of the star. In terms of feedback, this is accounted for in VESTRAL, as all newly formed stars wait a free-fall time before their evolutionary processes i.e. radiative feedback begin. However, in terms of measuring $\sigma_{\rm age,\star}$, this still implies a floor to the value we can resolve in the simulations.

\begin{figure*}
\centering
\includegraphics[angle=0,width=0.96\textwidth]{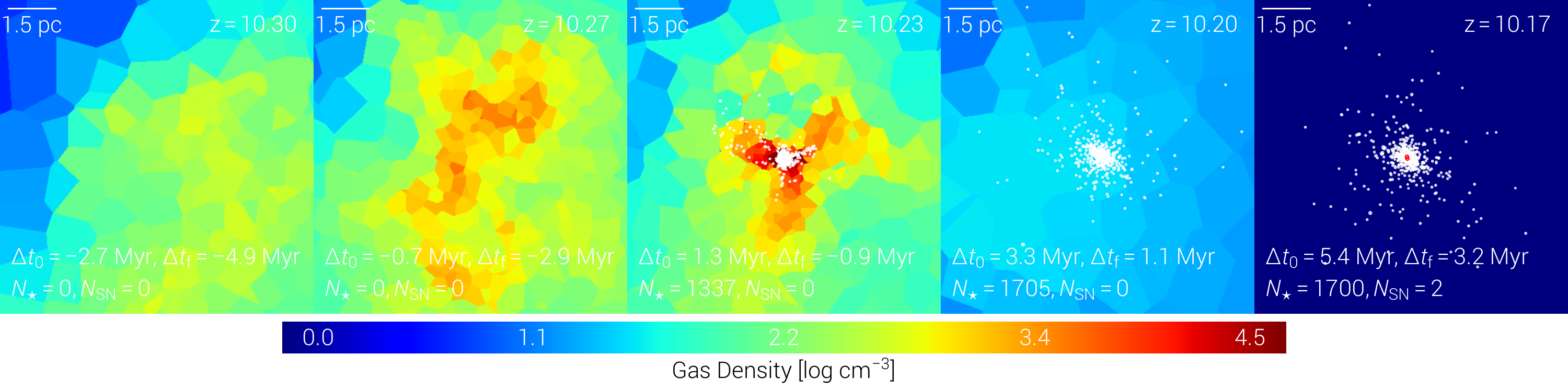}
\includegraphics[angle=0,width=0.96\textwidth]{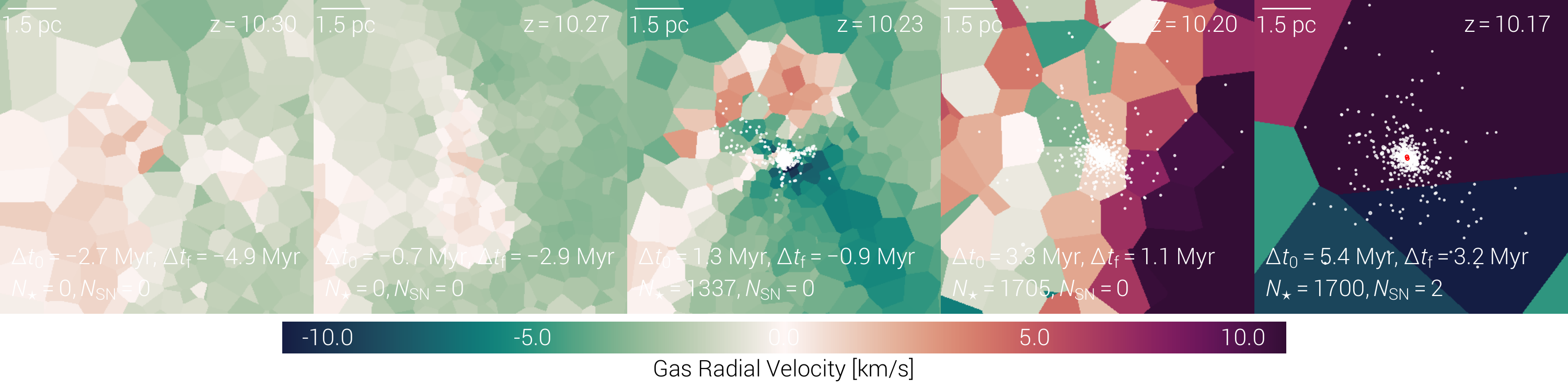}
\includegraphics[angle=0,width=0.96\textwidth]{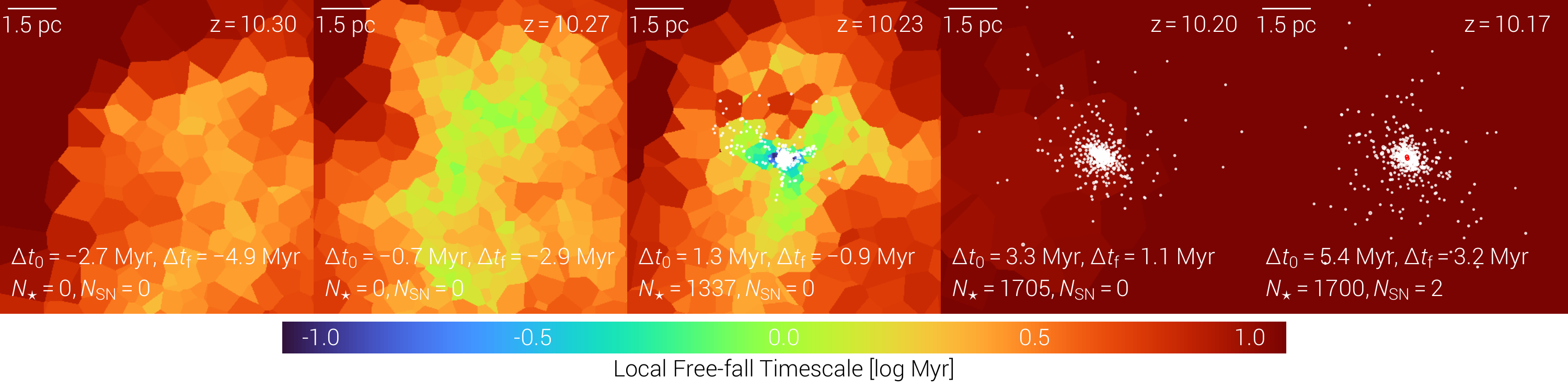}
\includegraphics[angle=0,width=0.96\textwidth]{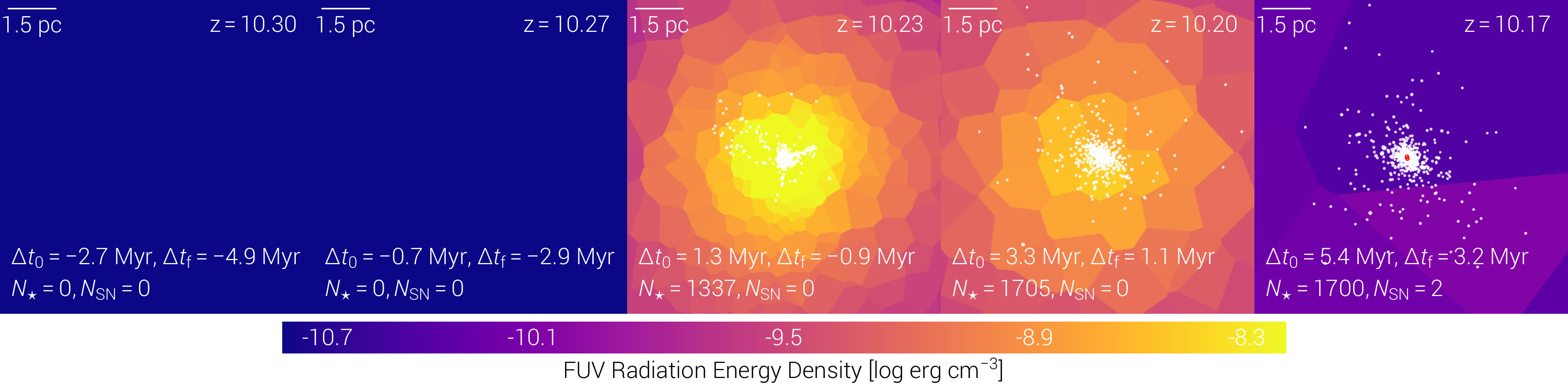}
\caption{ The birth process of star cluster formation in VESTRAL. Each row shows a time series, with redshift decreasing towards the right. We focus on small-scales: each panel is only 10\,pc across. This particular star cluster (ID 90 from h311384) begins to form between the second and third panels, at $z \simeq 10.25$, and terminates its growth between the third and fourth panels. Annotations provide $\Delta t_{\rm 0}$, the time since the first member star forms, and $\Delta t_{\rm f}$, the time since the last member star forms. Negative values indicate the future, i.e. the cluster has not yet formed. We indicate the total number of stars (inside the visible region) $N_\star$, as well as the number that have exploded as supernovae $N_{\rm SN}$. The total number of stars peaks at $N_\star \simeq 1705$ and then immediately starts to decline as a result of dynamical ejection, stripping, and disruption. From top to bottom, the four rows show: gas number density, radial velocity in the center-of-mass rest frame of the star cluster, local free-fall time, and FUV radiation energy density. In all cases, a Voronoi slice of the gas avoids projection effects and highlights gas properties near the core of the collapsing cloud. All individual stars in this region are shown in white (none exist in the first two panels), while those that have exploded as core-collapse SNe are marked in red.
 \label{fig_birth_sequence}}
\end{figure*}

\subsubsection{The birth of a star cluster}

Figure \ref{fig_birth_sequence} visualizes the collapse and formation of a single star cluster. We select it at random at $z=5.5$, where it has a stellar mass of $5800$\msun, 1503 remaining member stars (including 65 core-collapse SNe), and a size of $2.5$\,pc, and track it back to its formation, which occurs at $z \simeq 10.25$, 580\,Myr earlier. Each row depicts a separate physical quantity, from top to bottom: gas density, cluster-centric radial velocity, local free-fall time, and local interstellar radiation field (ISRF) in terms of the FUV energy density. Each is a thin slice of the gas, centered on the cloud/cluster. From left to right, we show five sequential snapshots, spaced roughly 2\,Myr apart. In each panel, $\Delta t_0$ gives the time since the formation of the first star, and $\Delta t_f$ the time since the formation of the last start, negative values indicating the future.

This particular star cluster begins to form between the second and third panels at $z \simeq 10.25$, and terminates its growth between the third and fourth panels, 2.1\,Myr later. Individual stars are marked by white dots. What we see is an initial cloud of gas with densities of $>10\,\rm{cm}^{-3}$ on $10$\,pc scales and densities of $\gtrsim 100\,\rm{cm}^{-3}$ on few parsec scales. For reference, the gravitationally bound gas mass prior to the onset of star formation is $\sim 10^{4.8}$\msun, giving a star formation efficiency $M_\star / M_{\rm gas} \sim 0.13$. Self-gravity causes the cloud to collapse on roughly the free-fall time of a few Myr, with kinematics dominated by slow inflow (green) towards the center. By the middle panel, more than half of the stars have formed, but the cloud continues to collapse. It has reached densities of $\gtrsim 10^5\,\rm{cm}^{-3}$ across the central parsec, where the local free-fall time has decreased to $<100\,\rm{kyr}$.

Stars that have undergone core-collapse and exploded as supernovae are marked in red. However, SNe only occur in the last column, where there are two. Instead, what we see is the rapid onset of a strong, local radiation field, with energy densities many orders of magnitude above the pre-existing background. Between the third and fourth columns the combination of photoionizing and FUV radiation heats and ionizes the gas. This begins to quickly disrupt the cloud, pushing gas outwards, and by the final column the birth gas cloud is completely dispersed and the star cluster is gas-free. Early radiative feedback from massive stars disrupts the gas before any supernovae occur \citep{dale13,kim18b}. This is similar to behavior also seen in present-day star-forming regions \citep{schinnerer24}.

The number of stars in the visible region is labeled $N_\star$, and we see that this number already begins to decrease by the last time shown. As described above, by $z=5.5$ the number has decreased by a further $\sim 10$\% to only 1500 member stars. In addition to stellar death, this also reflects the ejection of stars from the birth cloud environment i.e. runaway stars \citep{polak24b}. While we do not resolve the close star-star interactions that would result in strong scatterings and dynamical ejection \citep{kong26}, we do resolve the turbulent velocity structure imprinted by the collapsing gas, and this may be significant in the high-redshift ISM of VESTRAL galaxies \citep{saha27}.

In addition to the properties shown, we also remark that the ambient gas-phase metallicity in this region is $\sim 0.1-1$\% solar, and this value quickly enriches to $\sim 10$\% solar by $\Delta t_0 = 5$\,Myr. For reference, the stars of the final cluster at $z=5.5$ have a mean metallicity of $0.0015\,\rm{Z}_\odot$ and a small metallicity spread of $< 10^{-4} \,\rm{Z}_\odot$ \citep[as is the case for Milky Way clusters;][]{krumholz19}. This is a general feature of our lower mass clusters, that are made up of a single stellar population i.e. single episode of star formation, although more massive clusters can be more chemically complex (\textcolor{blue}{Schneider et al. in prep}). While the surrounding hydrogen is entirely neutral prior to cluster formation, it undergoes complete ionization across this 10\,pc region by $\Delta t_0 = 3$\,Myr, due to the significant output of ionizing radiation from young stars. The collapsing cloud has low temperatures ranging from $\sim 100$\,K in the core to $\sim 1000$\,K in the outskirts. These values are high by low-redshift standards, where characteristic temperatures are closer to $\sim 10$\,K and $\sim 100$\,K in the densest gas and outskirts, respectively \citep{mckee07}. This may be a consequence of the lower metallicity environments of high-redshift star formation \citep{tacconi20}. A complete multi-phase temperature structure persists in the middle panel at $\Delta t_0 = 1.3$\,Myr. However, by the next image 2\,Myr later, the surrounding gas out to 10\,pc is uniformly $\sim 10^4$\,K. Hot $T > 10^5$\,K gas emerges only in last panel as supernovae begin to explode (not shown).

\begin{figure*}
\centering
\includegraphics[angle=0,width=0.9\textwidth]{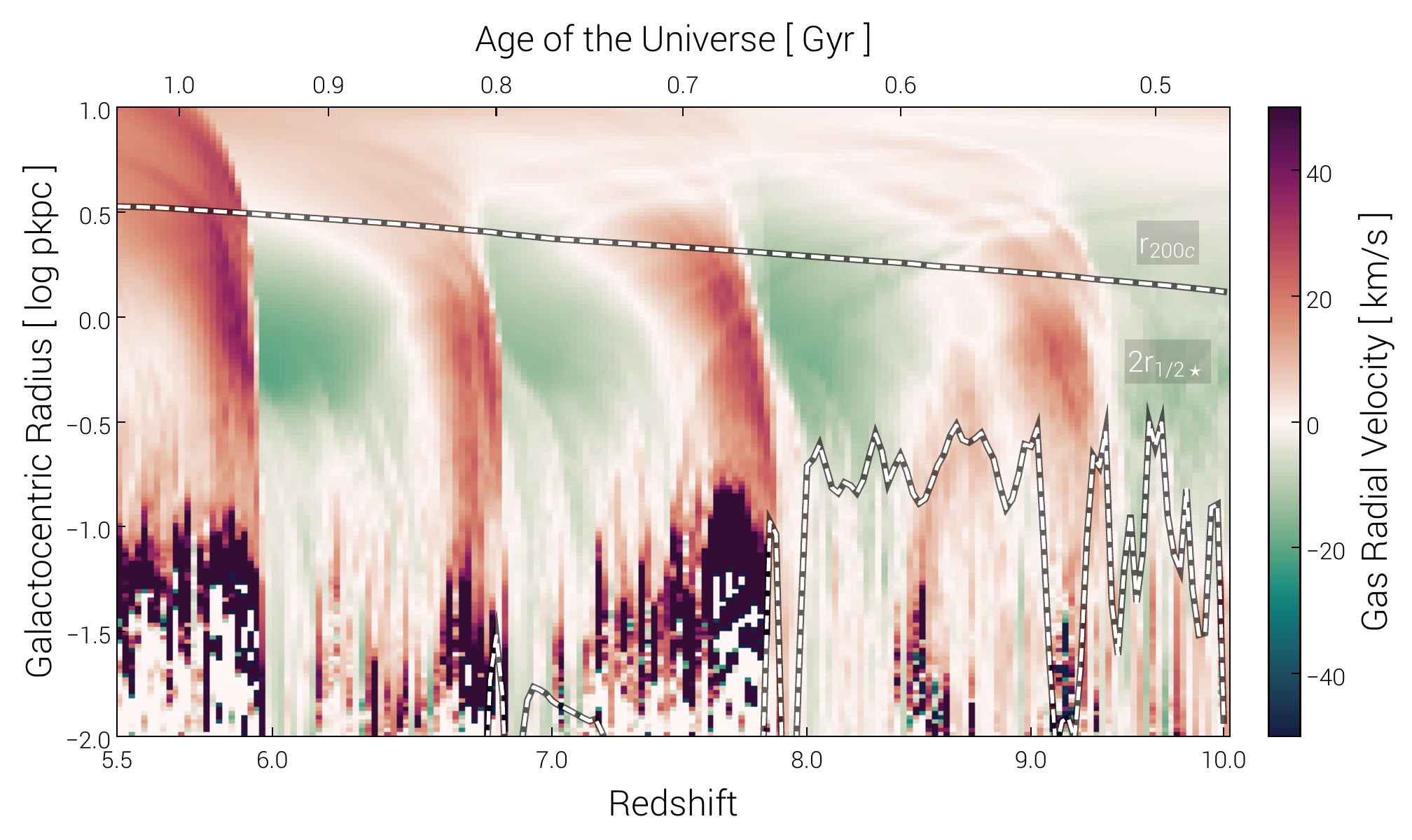}
\includegraphics[angle=0,width=0.9\textwidth]{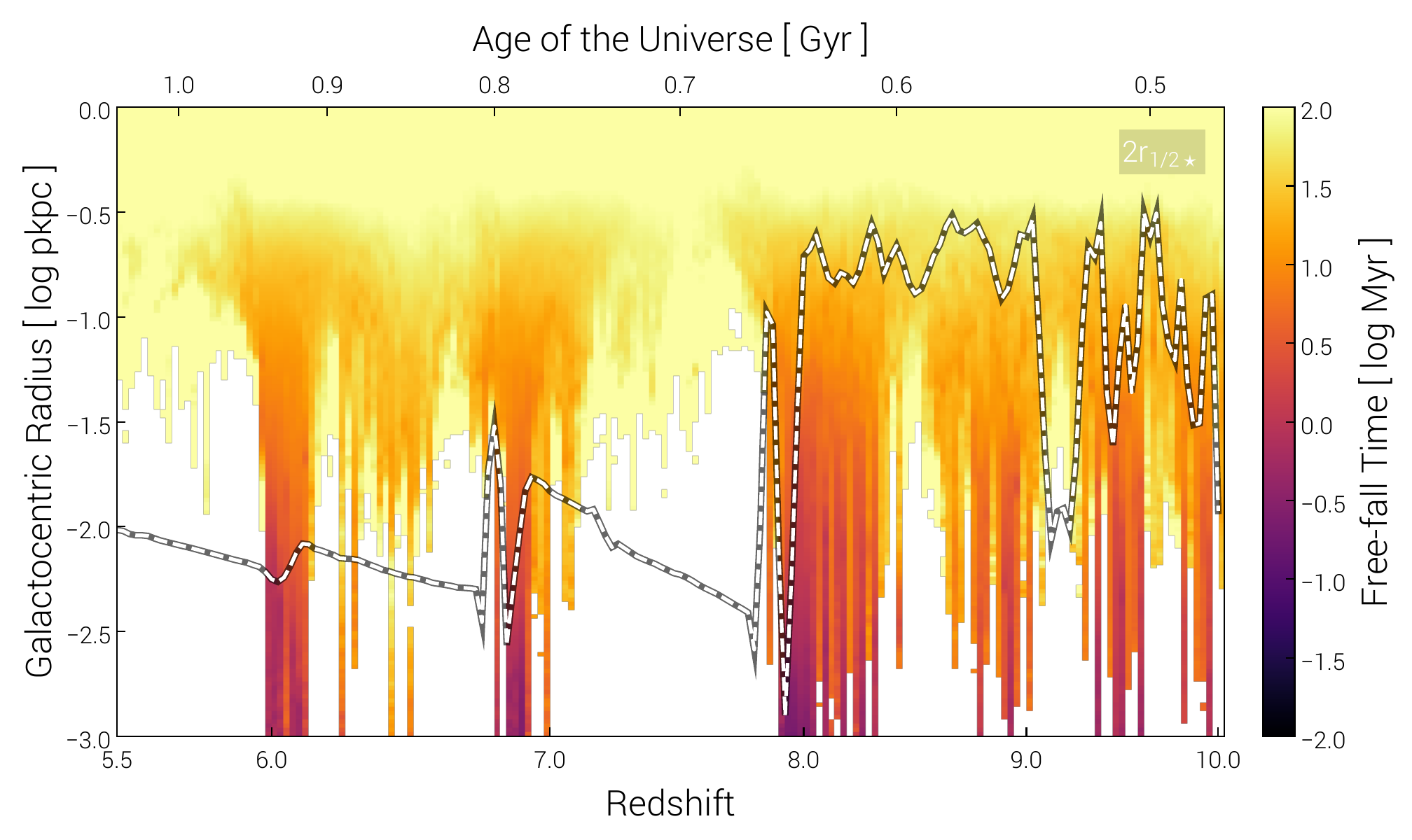}
\caption{ Top panel: profiles of mean gas radial velocity (color), as a function of galactocentric distance (y-axis) and redshift (x-axis), i.e. space-time diagram of gas motion on the scale of the galaxy (h311384). Quasi-episodic starbursts are associated with periods of strong galactic-scale outflows, interspersed with periods where gas flows through the halo and galaxy scales are instead inflow dominated. Bottom panel: showing instead local gas free-fall time, and zooming in to the galaxy itself, with the distance axis from 10\,pc to 1\,kpc.
 \label{fig_prof2d}}
\end{figure*}

\subsubsection{Galaxy-scale triggers of cluster formation}

The local triggering of star cluster formation across cosmic time is also driven by the evolving, global properties of the parent galaxy and host halo. Figure \ref{fig_prof2d} examines space-time diagrams of mean gas radial velocity (top) and free-fall time (bottom). That is, we show the evolution of radial profiles from the center of the galaxy (y-axis) of these two quantities, as a function of time (x-axis). We focus on a single galaxy, as an example of general behavior. Two dashed lines mark the evolving galaxy stellar size (twice the stellar half mass radius; smaller) as well as the virial radius of the halo ($r_{\rm 200c}$, top panel only).

We observe a quasi-episodic behavior of self-regulation. From halo down to galaxy scales, periods of strong gas inflow (green) increase gas density and pressure, shortening $t_{\rm ff}$ and causing star formation. The resulting stellar feedback injects energy that terminates star formation and drives strong outflows (red), that escape past the halo virial radius but show signs of return i.e. recycling within $\sim 10$\,kpc. This is particularly true at earlier times, where the gravitational potential is less developed. The large-scale extent of metal enrichment and the degree to which enriched material returns (\textcolor{blue}{Kapahtia et al. in prep}) will set the metallicity of gas available for subsequent generations of cluster formation. In this particular system, this behavior repeats every $\sim 150$\,Myr, and represents an instance of the high-redshift galactic baryon cycle. In addition, a rapid compaction type event occurs at $z \sim 8$, where the stellar half mass radius drops from $\sim 100$\,pc to $\lesssim 10$\,pc \citep{nelson27a}.

Periods where gas inflows drive down the gravitational free-fall time are visible as vertical purple streaks (lower panel). These occur prominently at $z \simeq 8$, $7$, and $6$. We have already seen that the star cluster formation rate has peaks at roughly these same times (Figure \ref{fig_ages}). It is possible that these periods also reflect enhanced cluster formation efficiency $\Gamma$, as we discuss below, which implies possible correlations between $\Gamma$ and halo or galaxy-scale properties. As this analysis is radial, it does not directly demonstrate whether low $t_{\rm ff}$ regions occur in the center of the galaxy or in off-center localized regions such as rings or clumps. Visual inspection suggests that both instances can occur: central gas density accumulations reach the highest cluster formation rates and cluster masses, while localized collapse also occurs off-center (Figure \ref{fig_birth_sequence} is an example). In both cases, this supports a density-driven formation picture. In addition, the strongest low-$t_{\rm ff}$ features clearly extend all the way to the center at $< 1$\,pc, indicating the lack of a pile-up or radial barrier such as a disk edge \citep{seo13}.

The leftward lean and slope of the outflow fan-like features (in red) reflect outflow velocity and show the deceleration of galactic-scale outflows. The values of outflow velocity in $\rm{km\,s^{-1}}$ should not be over-interpreted here: by using the mean, we effectively combine outflows and inflows, as both exist at all times and radii. Actual magnitudes of outflow velocities in VESTRAL galaxies can reach $\sim 100-1000 \,\rm{km \,s^{-1}}$ \citep{smith27}.

We have already seen that star cluster formation is accompanied by prompt and complete gas expulsion (Figure \ref{fig_birth_sequence}). Galactic-scale gas ejection may be related to, or even driven by, cluster-scale gas ejection. Likewise, the slope of the accretion episodes with time (in green) as well as the decrease of $t_{\rm ff}$ (purple, lower panel) shows that the onset of periods of star cluster formation is relatively fast. Although a time-lag exists between halo-scale inflows, galaxy-scale inflows, and clustered star formation, these are of order the free-fall time i.e. $\lesssim 10$\,Myr at 100\,pc and $\lesssim 1$\,Myr at 10\,pc. Short free-fall times imply that gas can collapse faster than feedback can disrupt it, leading to conditions of high local star formation efficiency per free-fall time. This regime is essential for the formation of bound clusters \citep{bonnell11}.

\begin{figure*}
\centering
\includegraphics[angle=0,width=0.47\textwidth]{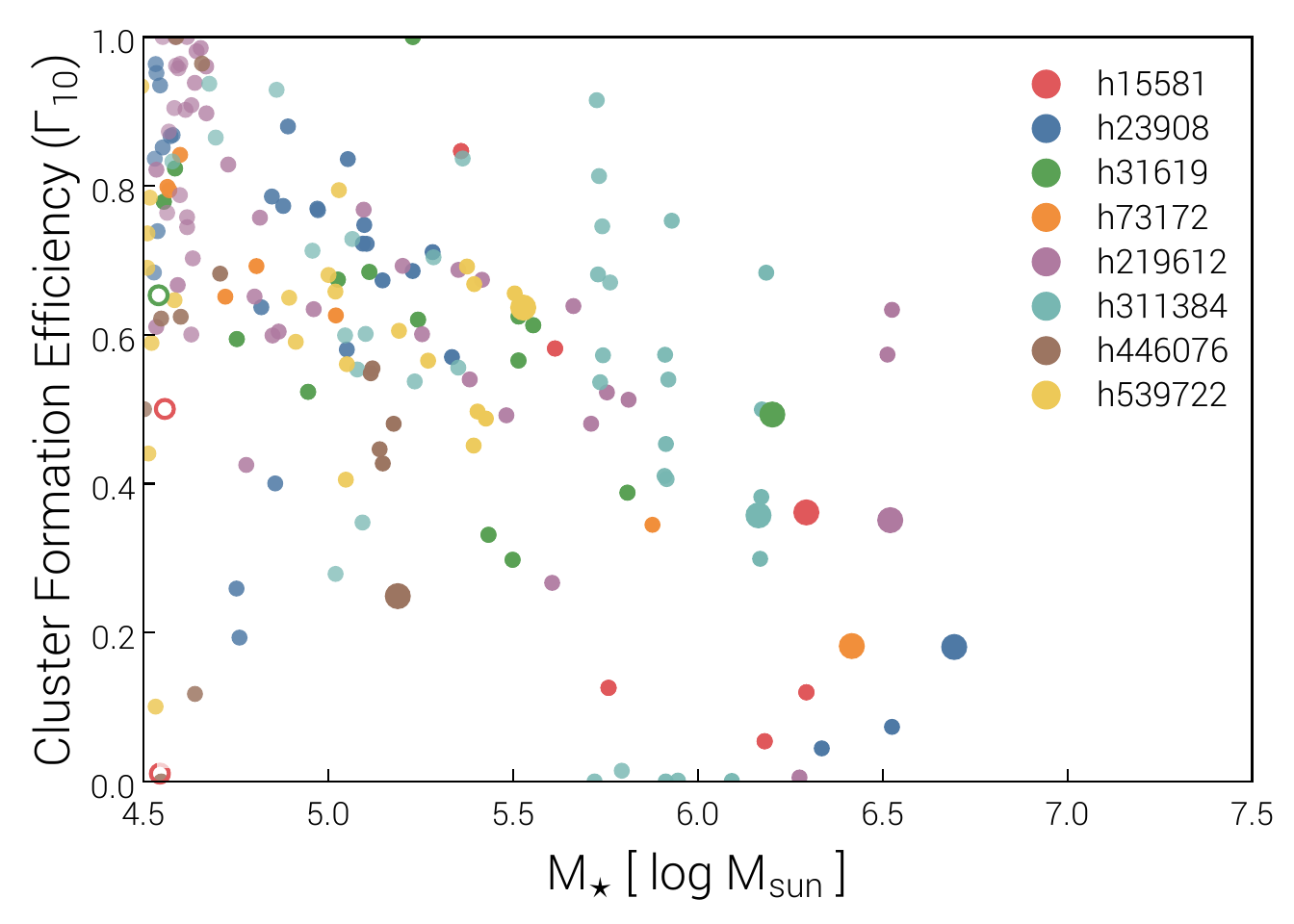}
\includegraphics[angle=0,width=0.47\textwidth]{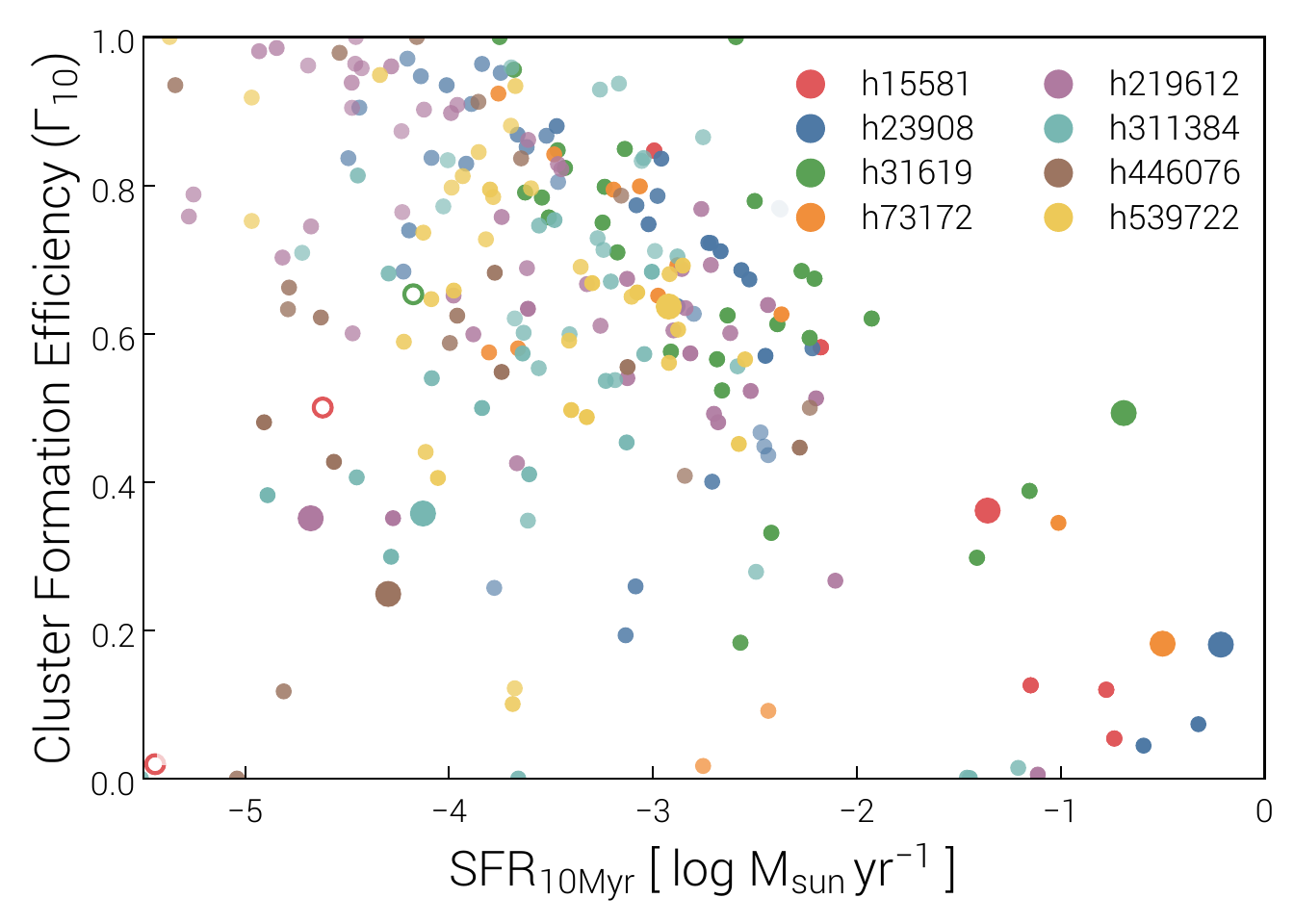}
\includegraphics[angle=0,width=0.47\textwidth]{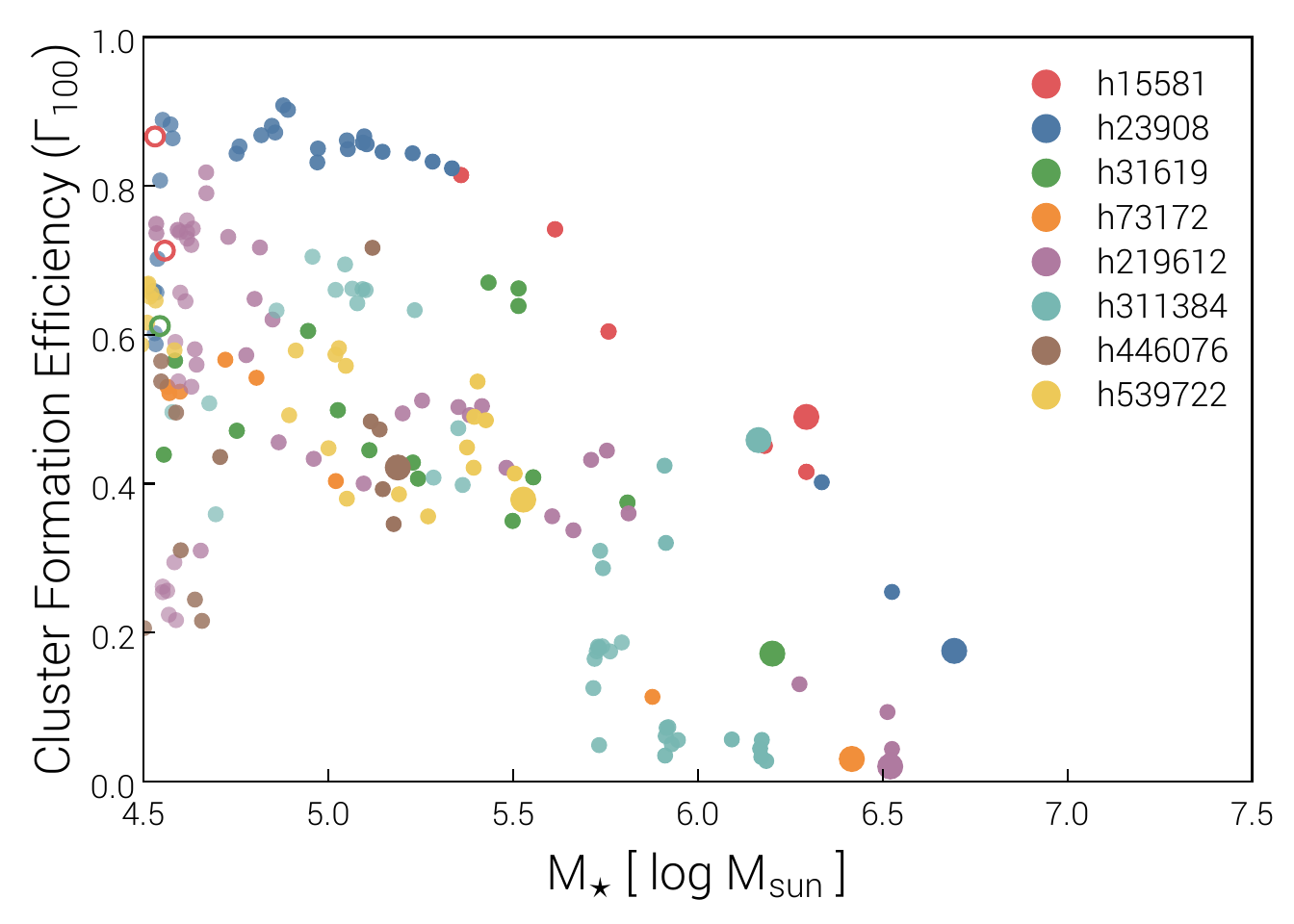}
\includegraphics[angle=0,width=0.47\textwidth]{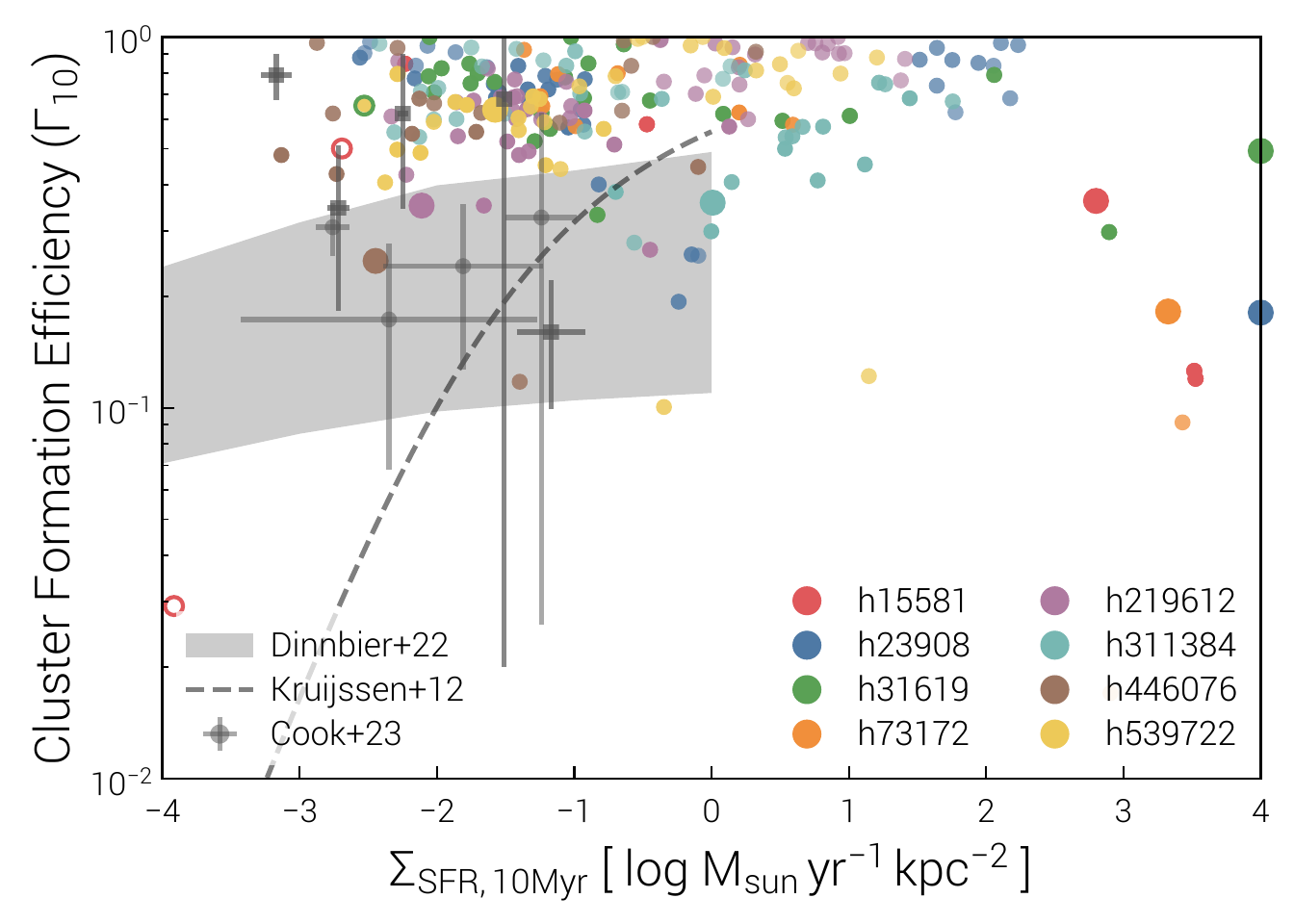}
\caption{ Cluster formation efficiency in VESTRAL, defined as $\Gamma = M_{\rm cl} / M_{\star}$ the ratio of stellar mass in star clusters to the galaxy (i.e. total halo) stellar mass formed. The top panels consider $\Gamma_{10}$, including clusters with ages less than 10\,Myr and the galaxy star formation averaged over the same time period \protect\citep[top panels; following][]{bastian08}. The age of a cluster is the mass-weighted mean age of its member stars. The bottom left panel instead shows the CFE $\Gamma_{100}$ for intermediate age star clusters, with $\rm{10\,Myr < t_{\rm age} < 100\,Myr}$, normalizing by the galaxy 100\,Myr averaged SFR. The left column compares $\Gamma$ to the galaxy stellar mass. The upper right panel instead shows $\Gamma_{10}$ as a function of the galaxy star formation rate, while the lower right panel considers the correlation with star formation rate surface density $\Sigma_{\rm SFR}$ including comparisons to models \protect\citep{kruijssen12,dinnbier22} and low-redshift observations \citep{cook23}. In all cases, we show final values (large solid circles), evolutionary tracks of each back in time (small solid markers), and additional non-primary central galaxies (open circles). 
 \label{fig_cfe}}
\end{figure*}

\subsection{Star Cluster Formation Efficiency}

A large fraction of stars in VESTRAL galaxies are formed in clusters, and a large fraction of the stellar mass of these high-redshift galaxies is made up of clusters. Figure \ref{fig_cfe} computes the cluster formation efficiency, defined as $\Gamma = M_{\rm cl} / M_{\star}$ the relative ratio of total stellar mass formed in clusters to the total stellar mass formed in the galaxy, over some time period \citep[following][]{bastian08}. We consider $\Gamma_{10}$, taking young star clusters with ages less than 10\,Myr, and $\Gamma_{100}$, that instead considers intermediate age clusters with $\rm{10\,Myr < t_{\rm age} < 100\,Myr}$. Observations suggest $\Gamma_{10} \sim 10 - 40$\% in local Universe dwarf galaxies, while $\Gamma_{100}$ is much lower, at the $\sim 1-10$\% level \citep{cook23}. The main driver is thought to be progressive disruption with increasing cluster age. However, while the mean $\bar{\Gamma}_{10} \sim 34$\% and $\bar{\Gamma}_{100} \sim 7$\%, there is large variation in the LEGUS dataset, with $\Gamma_{10}$ ranging from $7 - 80$\%.

Similarly, we find that $\Gamma$ is highly variable: from galaxy to galaxy, and as a function of time for single galaxies, with values between $\sim 0$ and $\sim 100$\%. The mean $\bar{\Gamma}_{10} \sim 65$\% across all galaxies and redshifts, while the mean $\bar{\Gamma}_{100} \sim 45$\%. This trend is in the same direction as the observed age-dependence of the CFE \citep{adamo20b}, where the rapid decline of $\Gamma$ with star cluster age is typically attributed to efficient disruption. The values themselves cannot be directly compared, as the observational $\Gamma$ is computed above some mass completeness limit, whereas we include clusters down to the resolution limit. Because of the steep slope of the mass function, including significant numbers of low mass clusters will increase the $\Gamma$ values in the simulations. Some galaxies have $\Gamma_{100} \ll \Gamma_{10}$, although this behavior is not universal. While we find $\Gamma_{100} < \Gamma_{10}$, our values for intermediate age clusters are larger than $z=0$ inferences of $\lesssim 10$\%, and this may reflect the need for additional disruption due to collisional dynamics \citep{lahen25}. 

The left panels of Figure \ref{fig_cfe} show the CFE as a function of galaxy stellar mass, with hints of an anti-correlation. More massive galaxies tend to have systematically lower $\Gamma$, and this is particularly true for $\Gamma_{100}$. This may reflect our ability to resolve external disruption mechanisms such as tidal interactions, that are stronger in more massive galaxies. Future higher-mass L16 runs will clarify this trend. The evolutionary tracks of points\footnote{$\Delta z = 0.2$ up to $z = 10$ for the lower mass runs, and up to $z = 15$ for the four high-mass halos that are still in progress.} are clearly higher at lower stellar mass, i.e. when these progenitors are at higher redshift. This is qualitatively consistent with expectations from semi-analytic models tied to gas surface density and pressure \citep{kruijssen12}, as well as observational inferences from the Sunburst galaxy at $z=2.4$ \citep{vanzella22}. However, if we consider redshift evolution, i.e. if we color the points by redshift (not shown), there are no clear global trends, indicating that the galaxy to galaxy diversity dominates over any dependence on cosmic epoch. Finally, the more massive galaxies (h15581, h31619, and h73172) reach similar stellar masses at $z=9-10$ instead of $z=5.5$, and have similar CFE, suggesting that any redshift trend is subdominant to the mass trend. In general, as a result of the variable assembly histories across our sample, some galaxies have their peak CFE at $z \gtrsim 10$ while others peak at $z \lesssim 7$.

Similarly, we see suggestions of an anti-correlation between CFE and galaxy metallicity (not shown). Physically, we would expect hotter gas at lower metallicity, such that higher density and so smaller size (at fixed mass) is needed to become Jeans-unstable. This could then yield a higher fraction of bound clusters. However, this is complicated by the positive correlation of the galaxy mass-metallicity relationship. Future work can control for this effect by studying regions with different metallicities within the same halo.

The upper right panel of Figure \ref{fig_cfe} examines the correlation between $\Gamma_{10}$ and galaxy star formation rate, which is minimal. Galaxies with higher 10\,Myr-averaged SFRs have slightly lower CFEs. This is somewhat counterintuitive, as one may expect periods of high CFE and high galactic SFR i.e. starbursts to coincide. However, the compactness of star formation is crucial. In addition, we note that the raw cluster formation rate CFR$_{10}$ is a strong positive function of both galaxy stellar mass and global SFR (not shown), reaching values as high as $\rm{CFR}_{10} \sim \rm{SFR}_{10} \sim 1\, \rm{M_\odot\, yr^{-1}}$ for the galaxies in our sample \citep[see][]{nelson27a}.

The lower right panel of Figure \ref{fig_cfe} explores the well-studied connection between CFE and star formation rate surface density $\Sigma_{\rm SFR}$. To do so we normalize the total stellar mass formed over the past 10\,Myr by $\pi r_{1/2,\star}^2$ adopting the stellar half mass radius as the aperture. We find hints of a non-monotonic relation $\Gamma_{10}(\Sigma_{\rm SFR})$ that peaks at $\Sigma_{\rm SFR} \sim 1-10\, \rm{M_\odot\, yr^{-1}\, kpc^{-2}}$ and is lower towards both lower and higher star formation rate surface density values. Across the literature, there is no consensus on the dependence of $\Gamma$ with $\Sigma_{\rm SFR}$. Some theoretical models suggest strong positive correlations \citep{kruijssen12}, while others determine essentially flat relations \citep{dinnbier22}. Observationally, \citet{cook23} conclude no dependence of CFR on $\Sigma_{\rm SFR}$, and we show both the $1-10$\,Myr (circles) and $\rm{H}\alpha$ (squares) binned data for comparison. Note that in all these cases, the surface densities considered span the lower end of our values i.e. $\Sigma_{\rm SFR} < 1\, \rm{M_\odot\, yr^{-1}\, kpc^{-2}}$ and should only be compared thereto. The possibly unique characteristics of the high-redshift $\Gamma(\Sigma_{\rm SFR})$ relation motivate additional exploration in the future.

\section{Discussion} \label{sec_discussion}

\subsection{Cluster dynamical evolution and the impact of softened gravitational forces}

\begin{figure}
\centering
\includegraphics[angle=0,width=0.47\textwidth]{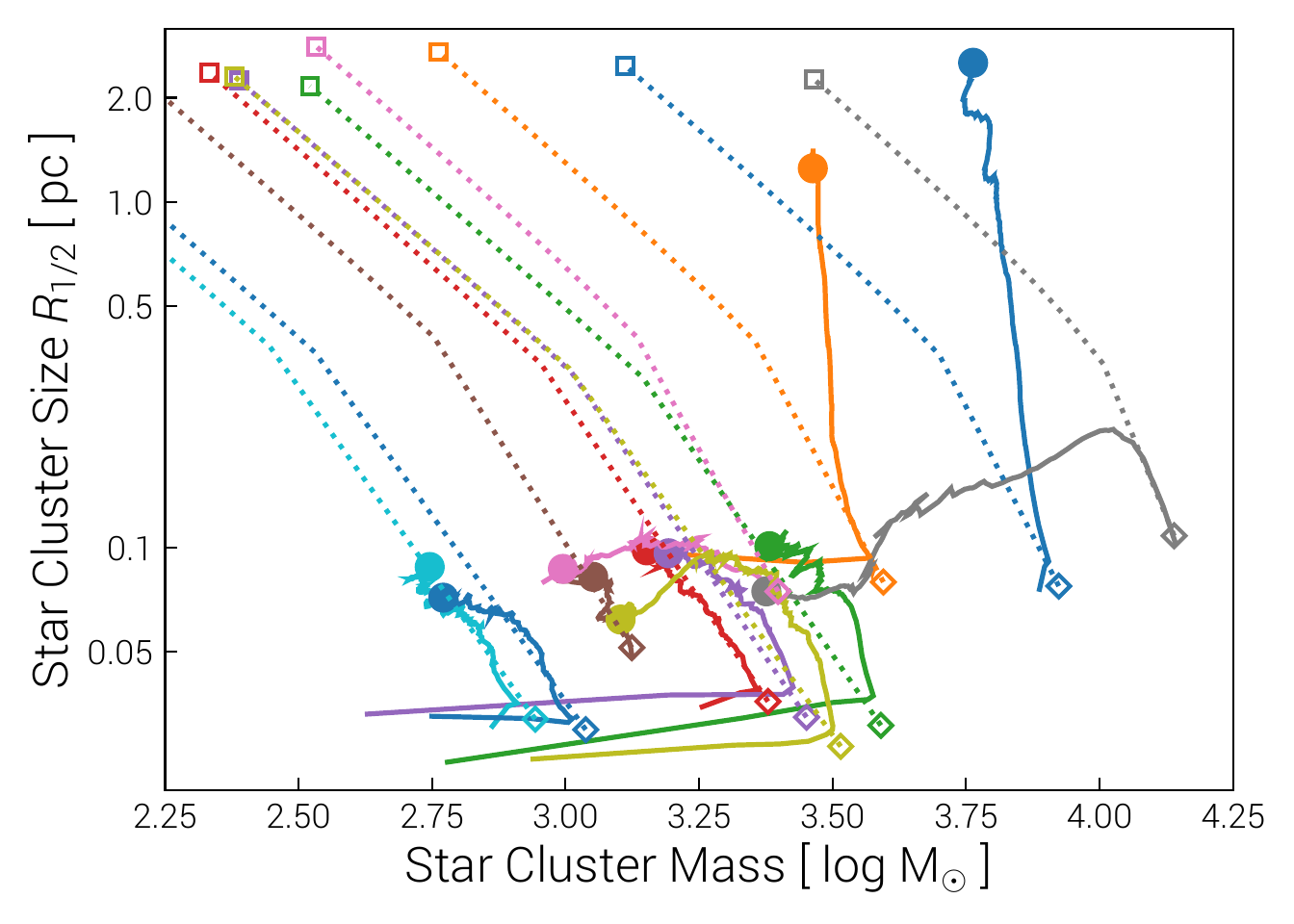}
\caption{ Time evolution of VESTRAL star clusters through the size-mass plane. We select eleven star clusters from h311384 that showcase the variety of characteristic behaviors. The evolutionary tracks are obtained from \texttt{Sublink\_gal}, that links subhalos between snapshots with a weighted cross-match of member stars. Results from the VESTRAL simulations themselves (solid) are contrasted against the expected evolution due to internal dynamics alone (dotted lines; see text). Filled circles are the final cluster properties at $z=5.5$ in VESTRAL. Open diamonds mark the maximum past mass, taken as $M_0$ for the alternative evolution model, that end at $z=5.5$ with the open squares.
 \label{fig_sizemass_evo}}
\end{figure}

What is the impact of the use of softened gravity on the formation and evolution of star clusters in the present simulations? Overall, we find this is less critical for the details of cluster formation, but significantly affects cluster evolution. As a result, we consider our analyses of the initial gas collapse, star cluster formation, and prompt gas evacuation on short time-scales ($\lesssim 10$\,Myr) robust and of most interest. In contrast, the longer term evolution of our clusters ($\gtrsim 10\rm{s} - 100\rm{s}$\,Myr) is compromised by the lack of collisional dynamics. Throughout, this has motivated our comparison between (i) the `final' i.e. evolved cluster properties directly from the simulations and (ii) the expectation from a simple dynamical model (Section \ref{subsec_model}) fit to star cluster simulations that include these effects.

\subsubsection{Simulated versus expected size and mass evolution}

To consider the implications, Figure \ref{fig_sizemass_evo} shows the time evolution of VESTRAL star clusters on the size-mass plane. Eleven clusters are shown, each with a different colored line, and randomly selected to cover a variety of different behaviors. The open diamonds show the snapshot of peak mass, which always occurs shortly after formation, and are taken as the initial conditions for the simple dynamical model, shown for each cluster with a dotted line terminating at $z=5.5$ with an open square.

A large fraction of clusters show their formation phase resolved in time i.e. across more than one snapshot. These are the horizontal features (e.g. purple, yellow, green) that capture the respective clusters rapidly increasing their early stellar mass during collapse. Essentially all clusters then experience size growth, often accompanied by mass loss due to stellar evolution, although the amount varies. These are vertical segments that slant left (e.g. light blue, dark blue, purple, yellow). The size change of VESTRAL star clusters across their lifetimes, i.e. from birth to $z=5.5$, is often appreciable, $R_{\rm 1/2} / R_{\rm 1/2,0} \sim 5-10$. However, in most cases this size evolution is still less than expected due to internal dynamical evolution. While the half dozen low mass cases end with $R_{\rm 1/2} \sim 0.1$\,pc, we would expect them to puff up by a further factor of ten, into the $\sim 1-2$\,pc regime. This expansion should also be accompanied by more substantial mass loss, and even complete disruption for the lowest mass clusters with the shortest relaxation times. In contrast, the direct mass loss captured in VESTRAL is $M_\star / M_{\star,0} \sim 0.5$ over typical lifetimes of a few hundred Myr. This primarily reflects stellar mass loss due to stellar evolution, while the dynamical ejection of stars is present only to a more limited extent.

Some clusters show substantial size expansion with negligible mass loss (e.g. orange, dark blue). Highly irregular tracks in particular could signify mergers i.e. hierarchical cluster assembly, although we defer this topic to future work. More rarely, and typically for more massive clusters, we see substantial mass loss, with $M_\star / M_{\star,0} \sim 0.1$ (e.g. gray line). In this case, the star cluster actually contracts and has a smaller final half-mass radius than at formation. This likely reflects strong tidal and/or dynamical interactions that provide an external cluster disruption mechanism.

\subsubsection{Softened versus collisional dynamics}

We turn to the drivers of these differences. As is common in cosmological simulations of galaxy formation, the VESTRAL simulations employ softened gravitational forces. In this case, the $r^{-2}$ force law is intentionally smoothed i.e. weakened below some length-scale, in order to suppress numerical discreteness, avoid short timestep restrictions, and give numerical convergence \citep{aarseth63,power03}. While fully sufficient for following the large-scale collapse of dark matter and gas and the formation of dark matter halos and galaxies \citep{efstathiou85,hernquist90}, softened gravity suppresses strong close encounters as well as large-angle two-body relaxation, and therefore prevents or at least suppresses physical phenomena that arise from (stellar) collisional dynamics \citep{binney08}. These include the formation of binaries, two-body and few-body scattering, dynamical ejection or evaporation, mergers and runaway interactions involving massive stars, mass segregation, and the relaxation-driven transfer of energy where heat flows from hot to cold regions and drives dynamical evolution \citep{portegies10}. The latter is particularly important for star clusters, where relaxation acts as an energy diffusion process due to the gradient of velocity dispersion \citep{spitzer87}.

In contrast, collisional N-body methods use unsoftened Newtonian forces, with close binaries and small multiples often integrated with regularization techniques \citep{heggie03}. As a result, they can directly resolve strong encounters, binary formation and hardening, and the resulting two-body relaxation. Recently, these highly accurate (and expensive) solvers are being combined with more traditional gravity schemes such as hierarchical tree or particle-mesh approaches. The GADGET+KETJU approach is a notable example \citep{rantala20,mannerkoski23}, combining a regularized integrator with the Gadget4 FMM solver \citep{springel21}. This method is applied in the GRIFFIN idealized galaxy simulations to resolve the internal dynamical evolution of star clusters \citep{lahen25}. Similarly, \citet{fujii21} develop ASURA+BRIDGE, combining a traditional Plummer softened tree-gravity solver with either a sixth order Hermite integrator or the PETAR tree-direct hybrid solver \citep{wang20b}. The torch framework also uses PETAR, connected to external stellar evolution models as well as the FLASH code for MHD \citep{polak24a}. Finally, the STARFORGE simulations couple a fourth-order Hermite integrator with the normal GIZMO solver, adopting a small constant softening of $\sim 20$\,AU. This allows collisional dynamics to be accurately resolved above this scale, while limiting the hardness of binaries with smaller separations \citep{grudic21}.

Our simulations share some interesting similarities. While the 4th-order Hermite scheme reaches the same accuracy with far larger steps than the second order leap-frog, the softened potential is the same, i.e. binaries with small separations are equally soft and relaxation is similarly modified.\footnote{Assuming that the tree force accuracy parameter is sufficiently small in AREPO. Note that we employ an error tolerance factor $\eta = 0.012$ that sets the acceleration-based timestep requirement $\Delta t = \sqrt{2 \eta \epsilon / |a|}$ and the standard tree-force accuracy parameters $\theta = 0.7$ with a maximum error tolerance of $0.0025$. In addition, we allow the gravity solver to switch from the tree-based estimator to a $\mathcal{O}(N^2)$ direct summation when the number of active particles/cells is below a threshold (30000 at L16). However, given our typical timestep hierarchy, we do not expect that the majority of the force calculations between stars in the L16 clusters are made with direct summation i.e. exact (softened) Newtonian gravity.} Our L16 stellar softening value of 0.4 comoving pc corresponds to $0.06$\,pc at $z=6$ and $0.03$\,pc ($\sim 6200$\,AU) at $z=14$, when star clusters begin to form. In contrast to STARFORGE, this larger value means that VESTRAL does not resolve any binaries of relevance. However, it is well-matched to the minimum gravitational softening of the gas ($0.3$ comoving pc), which is adaptive and so will generally reach comparable values at the high densities characteristic of clustered star formation.

As we have seen, these scales are comparable to the smallest cluster stellar half-mass radii. This suggests that softening sets an effective floor on cluster size, which is expected due to the saturation of the force within the softening length and a corresponding upper limit to the central densities set by the softened potential. There is no physical structural information below this scale. The impact on larger clusters is likely smaller, but it is hard to assess the direction of any systematic bias due to competing effects i.e. the lack of contraction due to core collapse as well as the lack of expansion due to dynamical heating.

Recently, \citet{kong26} present AREPO-CD, a method that includes star-by-star collisional N-body dynamics in AREPO. Star-to-star interactions switch to unsoftened gravity, while gas-star or gas-gas interactions remain softened. Compact stellar subsystems, including binaries or ongoing close encounters, are identified on-the-fly with a pair-wise timescale threshold and then evolved using a fourth-order forward symplectic integrator combined with slow-down algorithmic regularization \citep[SDAR; see also][]{rantala23}. Similar couplings have been made within the TORCH framework, combining FLASH hydrodynamics with PETAR for collisional dynamics \citep{polak24a}. These methods can capture the collapse of a gas cloud into a young star cluster, as well as its subsequent dynamical evolution, although not yet in the cosmological context.

The \citet{lahen25} GADGET+KETJU simulations present direct comparisons with their un-softened GADGET only counterparts. They first consider idealized N-body star cluster models, initialized with Plummer density profiles, masses of $6 \times 10^2 - 10^3$\msun, and half-mass radii of $\sim 0.2-0.3$\,pc, comparable to our clusters. They find that the softened gravity simulations do not lead to significant evolution of cluster sizes, and that changing the softening length from $0.1$\,pc to $0.001$\,pc has no impact on cluster size. In contrast, with unsoftened gravity, the star clusters experience strong size evolution: core contraction driven by mass segregation over $\sim$\,Myr time-scales causes outer regions to expand, increasing half-mass radii by up to an order of magnitude \citep{hislop22}. Close interactions push stars to less bound orbits where their velocities can start to exceed the cluster escape velocity, leading to ejection.

\citet{lahen25} also note that the total stellar mass and number of gravitationally bound star clusters are both unchanged in softened versus unsoftened runs, and that it is only in the subsequent mass loss where differences begin to emerge. Finally, in the context of idealized galaxy disk simulations, they conclude that the efficient dissolution of clusters (or the lack thereof) has a negligible impact on the role of feedback and the galactic baryon cycle e.g. outflow and star formation rates, and SN ambient environmental densities. As a result, more accurate long-term structural evolution of star clusters may not significantly change the evolution of their host galaxies. While all these results do not necessarily apply directly to our simulations, they provide general expectations for the limitations of softened gravity.

The cluster formation efficiency $\Gamma$ and, in particular, its age dependence is directly influenced by these details. In Figure \ref{fig_cfe} we have shown that $\Gamma$ is highly variable from galaxy to galaxy, and across relatively short timescales, complicating interpretations due to our small sample size. Nonetheless, we find that $\Gamma_{100}$ for older clusters is systematically smaller than $\Gamma_{10}$ for younger clusters, and that some galaxies have $\Gamma_{100} \ll \Gamma_{10}$, but not always. The direction of these trends is consistent with observations \citep{cook23}, but we expect that the magnitude is lower, due to the suppression of efficient cluster disruption. Interestingly, \citet{lahen25} do not find any age dependence of $\Gamma$ in their softened simulations. This may reflect differences in the initial conditions (idealized versus cosmological simulations), particularly in the time variability of star formation histories. Regardless, the principal difference of our VESTRAL results with respect to local Universe observations is the normalization, i.e. we have $\sim 20-30$\% larger CFEs regardless of age \citep{chandar23}. On top of numerical details, this may reflect physically more efficient clustered star formation at high redshift. 

The formation phase and the gas collapse process is driven by large-scale conditions, and VESTRAL well resolves these periods, including details of formation environment, triggering, formation timescales, and age spreads. In addition, our star-by-star treatment captures feedback-driven gas expulsion and the birth properties of the clusters, as well as subsequent mass loss due to stellar evolution, and to some extent tidal shocks and encounters, tidal stripping within the host galaxy, and dynamical friction in massive clusters. However, the subsequent long-term collisional evolution of the star clusters is not explicitly resolved. Evolved sizes, mass-loss histories, survival fractions, and binary and escaping population details are not directly captured. We therefore avoid any strong conclusions about survival or late-time cluster structure, i.e. topics that can be revisited with future work. In the context of high-redshift JWST observations, we expect that the associated biases of the clusters sufficiently massive to be observed will be smaller. This supports future direct observational comparisons of these formation-epoch properties, while late-time comparisons and the fate of our star clusters towards $z=0$ will require additional modeling.

\subsection{Fragmentation, collapse, and numerical resolution}

The process of gravitational collapse and fragmentation is closely linked to numerics and numerical resolution. In general, care must be taken that collapse is sufficiently resolved, i.e. that the thermal Jeans mass remains larger than the available mass resolution \citep{bate97}. For Lagrangian approaches, this is aided by an adaptive gravitational softening length tied to local cell (or kernel) size, so that the local Jeans length $\lambda_{\rm J} = (\pi c_{\rm s}^2 / G \rho)^{1/2}$ remains resolved \citep{truelove97,hubber06,federrath10}.

For reference, we recall the VESTRAL star formation model. We define gas that is locally unstable to gravitational collapse as star-forming, and stars can form when the local Jeans mass $M_{\rm J} = \pi^{5/2} c_{\rm s}^3 / (6 G^{3/2} \rho^{1/2} )$ falls below $8 m_{\rm gas}$. The value of $8$ is a free numerical parameter, and other simulations take other choices, including unity, i.e. further into the unresolved collapse regime. In VESTRAL, this implies that stars form when the Jeans length can no longer be resolved by at least two cells, per spatial dimension. We then adopt a constant efficiency of $\epsilon_{\rm SF} = 1$ per free-fall time $t_{\rm ff} = (3 \pi / 32 G \rho)^{1/2}$, giving a star formation rate of $\dot{\rho}_\star = \epsilon_{\rm SF} (\rho / t_{\rm ff})$. We also force gas to be immediately converted into stars if $(M_{\rm J} / m_{\rm gas}) < 1/2$, or when $n > 10^6 \,\rm{cm}^{-3}$. We do not model high-density cooling and chemistry relevant beyond this threshold. Finally, at this scale the adaptive gravitational softening of gas and the constant softening of newly forming collisionless stars is roughly matched.

The nature of collapse and fragmentation is also sensitive to Lagrangian versus Eulerian treatments of gas dynamics. \citet{hu23} compare star formation in an isolated dwarf galaxy disk run with four different numerical codes. Despite adopting the same star formation model, they find that the Lagrangian methods have more time-variable star formation, caused by differences in behavior when high density, collapsing gas regions approach the resolution limit i.e. grid scale. When the Jeans length begins to become unresolved, the Lagrangian methods are able to resolve collapse to much higher densities, primarily due to the lack of stabilization from a minimum cell size. In effect, small-scale self-gravity is better resolved and therefore stronger. In the context of star clusters, \citet{hislop22} highlight that at low star formation efficiency $\epsilon_{\rm SF}$, gas can collapse more before star formation, and that this results in more massive, and more gravitationally bound, clusters. In VESTRAL, our high value of $\epsilon_{\rm SF} = 1$ is effectively imposed at the quite high densities where SF occurs, $\gtrsim 10^5\,\rm{cm}^{-3}$. This allows efficient cluster formation, but the impact of other values and e.g. variable-$\epsilon_{\rm SF}$ models \citep{krumholz05,semenov16} may have different effects at different resolutions, and in different codes \citep{hu23}. The clustering of star formation (and subsequent supernovae) is clearly sensitive to the underlying numerics, and in VESTRAL our ability to resolve extreme clustering originates from the accurate, quasi-Lagrangian treatment of gas self-gravity in AREPO.\footnote{It is also apparent that clustered star formation in the VESTRAL galaxies can occur due to both thermal and turbulent fragmentation. Our high-redshift galaxies are characterized by a highly variable, high-pressure ISM perturbed by frequent mergers and high gas accretion rates. Turbulence and compression, also due to supernovae feedback, may play a large role in gas fragmentation.}

Figure \ref{fig_birth_sequence} shows the temporal evolution of a forming cluster, where we emphasize that the birth gas cloud is completely dispersed and the star cluster is gas-free after a few Myr. A large fraction of the initial gas mass goes into forming stars, and the subsequent `complete' gas loss reflects post-formation behavior. A high star formation efficiency is generally thought to be required in order to form bound clusters, and to avoid the infant mortality effect \citep[classically, $f_\star > 0.5$;][]{hills80}. Numerical simulations place the threshold value closer to $f_\star \gtrsim 0.25$, depending on cloud conditions \citep{he19} and in particular on the gas expulsion timescale \citep{dominguez21}. We have not attempted to identify or define the parent gas clouds of our star clusters. Future work can make this connection to study the initial cloud mass function and conversion efficiencies ($f_\star$).

For quasi-instantaneous gas removal i.e. $t_{\rm disperse} \ll t_{\rm dyn}$, the star cluster size should adjust as $r_{\star} / r_{\star,0} = f_\star / (2 f_\star - 1)$ where $r_{\star,0}$ could also be interpreted as the gas cloud size. For reference, $r_{\star} / r_{\star,0} \sim 1.1 \,(3)$ for $f_\star = 0.9 \,(0.6)$. This early size evolution due to the re-establishment of dynamical equilibrium will be consistently captured in VESTRAL, but Figure \ref{fig_sizemass_evo} shows little hint of such rapid early evolution. The dynamical timescales of our low-mass clusters are short, $t_{\rm dyn} = (G M / r^3)^{-1/2} \sim 10^4 - 5 \times 10^5$\,yr for a $10^3$\msun cluster at $r = \{0.1 - 1\}$\,pc. Their response will therefore be in the adiabatic regime, where $r_{\star} / r_{\star,0} = 1/f_\star$ i.e. less expansion. At the same time, Figure \ref{fig_ages} indicates that most clusters we identify are strongly gravitationally bound (according to the crossing time argument), as expected given our identification of clusters based on Subfind. Further, we expect that the boundedness is a robust outcome despite the softened dynamics \citep[see discussion in][]{sike26}. Overall, this suggests that star cluster formation in VESTRAL high-redshift galaxies occurs with high star formation efficiencies.

\subsection{Pathways to intermediate-mass black holes}

Our results show how high resolution, star-by-star cosmological galaxy formation simulations naturally produce compact and gravitationally bound star clusters with a wide spectrum of cluster masses. Due to their high densities, these are precisely the conditions thought to facilitate the formation of intermediate mass black holes via collisional processes including runaway stellar mergers \citep{fujii24,rantala24}. In particular, resolving the hierarchical assembly of IMBHs in dense star clusters is one of the principal applications of `direct' N-body simulations that resolve collisional dynamics with unsoftened gravity. Note that the VESTRAL simulations do not directly model IMBH formation via such a process. Instead, we discuss the relevant ingredients that are already present, the informative aspects of the current simulations, and future directions.

There are three principal pathways to IMBH formation in star clusters. First, runaway stellar collisions can form a very massive star (VMS), that then collapses into an IMBH \citep{portegies2002}. Mass segregation preferentially brings high-mass stars into the cluster core, where repeated collisions build a VMS, so long as the core collapse timescale is shorter than the VMS lifetime \citep{gurkan04,simonato26}. Second, rapid gas accretion into the center of a forming cluster can feed a massive growing protostar via accretion \citep{gieles18}. The high rates of mergers and gas inflows, as well as short free-fall timescales at high density, are conditions needed for such sustained accretion \citep{hosokawa12,hosokawa13}. Third, an IMBH could assemble from hierarchical growth of stellar-mass black holes \citep{miller02,gerosa21}. In this case, stellar remnant BHs up to $\sim 100$\msun can sink to the core and merge, potentially through multi-body interactions and via binaries \citep{antonini19,mapelli21}. 

In contrast to direct collapse and Pop III remnant based IMBH formation, all three formation channels within star clusters can operate preferentially in metal-enriched, dense environments, as opposed to more pristine and isolated early halos \citep{bromm03,devecchi09,chon20}. In addition, a hierarchical assembly nature means that the corresponding merger events would produce gravitational wave signals, possibly detectable by future space-based (LISA) and ground-based (e.g. Einstein telescope) missions \citep{mapelli10,arcasedda21,purohit24}.

Our simulations already provide relevant inputs. For runaway stellar collisions, VESTRAL gives expectations for the initial properties of clusters including their central densities. It also directly provides the fully sampled stellar populations, including e.g. the frequency and stochasticity of massive stars as a function of cluster mass.\footnote{In this context, we recall that the IMF is an assumed input to our simulations, and not a self-consistently predicted output.} We also sample the age spreads i.e. time-resolved formation histories of stars in clusters, and this controls the possibility of collisions versus short stellar lifetimes. 

In terms of rapid gas accretion, the simulations self-consistently resolve gas flows down to $\sim 0.1-0.01$\,pc i.e. up to densities of $\sim 10^6 \,\rm{cm}^{-3}$. Central stellar densities in young clusters can reach $\sim 10^{12} \,\rm{M}_\odot \,\rm{kpc}^{-2}$, preferentially in more massive systems (Figure \ref{fig_surfdens}), while unresolved core collapse on $\lesssim$\,Myr time-scales would increase these densities further, competing against longer-term dynamical evolution that should rapidly depress these extremes. The associated gas inflow rates can exceed $\gtrsim 10 \,\rm{M}_\odot \,\rm{yr}^{-1}$ \citep{smith27}, particularly for clusters forming at the centers of their halos. In these cases, ultra-rapid collapse facilitates the formation of high-mass nuclear star clusters with $M_{\rm \star,cl} \gtrsim 10^4$\msun (\textcolor{blue}{Pillepich et al. in prep}).

With respect to hierarchical mergers of remnants, VESTRAL models the end-of-life fates of all individual massive stars. This includes white dwarf (WD), neutron star (NS), and black hole (BH) remnants. As a result, we already have a census of stellar-mass BHs in each star cluster. Broadly speaking, these make up only $\sim 1$\% of all remnants by number, but contain $\sim 85$\% of the total remnant mass (Figure \ref{fig_members}). VESTRAL galaxies are populated with tens of thousands of stellar-remnant BHs, reaching masses as high as $\sim 100$\msun. However, all stellar remnants become massive tracers that act only gravitationally. In particular, our current model does not follow the subsequent evolution of these BHs. They do not accrete gas from their surroundings, produce any feedback, or merge with each other, or with stars.

To explore these three scenarios further will require collisional dynamics, either via post-processing estimates of collision rates, via external N-body simulations of cluster initial conditions extracted from VESTRAL, or via future cosmological simulations that directly incorporate collisional stellar dynamics.

\subsection{Proto-globular clusters and the link to JWST observations}

Finally, in this work we have focused on the lower mass end of the star cluster mass function, $M_{\rm cl} \lesssim 10^5$\msun. Given the steep slope of $\phi(M_{\rm cl})$, these are by far the most numerous and relevant objects. This is particularly true given the relatively low mass parent galaxies in our current VESTRAL sample, where it is difficult simply to accumulate sufficient baryonic mass to build massive star clusters with $M_{\rm cl} \gtrsim 10^5$\msun. Such star clusters do (rarely) exist. In particular, if we consider (currently available lower resolution L14 and L15 versions of) the most massive halos at $z=5.5$, we find 17 high-mass clusters with $M_{\rm \star,cl} > 10^5$\msun across the VESTRAL sample.

These are candidate proto-globular clusters (GCs). Their compactness, boundedness, rapid formation, and high-pressure birth environments are all suggestive of the conditions thought to form GCs \citep{fall85,elmegreen97}. Their early formation epoch ($z>6$) coincides with the era when much of the old i.e. metal-poor GC population must have formed \citep{moore06,marinfrench09}. As a result, these represent the birth population from which some surviving subset would become $z \sim 0$ GCs \citep{li17b,choksi18,ma20}. Future work can focus on the formation scenarios, and early-time properties, of proto-GCs in VESTRAL. Of particular interest will be unique chemical signatures, including nitrogen enhancements and distinct Na-O and Mg-Al patterns \citep{bastian18}. Self-enrichment may drive many observed trends \citep{gratton19},\footnote{Our stellar wind and AGB enrichment channels occur once, at end of life. This choice was adopted as a physical and numerical simplification, and is justified as almost all envelope ejection and nucleosynthetic yield return occurs on short time-scales near end of life, for AGB as well as massive stars \citep{iben83,smith14}.} although abundance anti-correlations may be inherited at birth from the chemistry of the high-redshift ISM \citep{mcclymont26b}. Our star-by-star approach with explicit yields and winds will allow the tracking of enrichment and re-accretion of polluted gas within star clusters.

The massive end of the star cluster population is also the most connected to high-redshift observations. Resolved lensed systems at $z \gtrsim 6$ such as the Sunrise Arc, Cosmic Gems, Firefly Sparkle, and so on are likely detecting this proto-GC regime of star clusters, rather than the much more abundant lower mass systems \citep{vanzella23,adamo24,mowla24}. Simultaneously, signatures of IMBH or VMS formation such as high-ionization lines, unusual abundance patterns, or multi-wavelength counterparts would be most readily observed in higher mass star clusters \citep{cann18,greene20,marqueschaves24}. Finally, the most abundant and constraining data on star clusters comes from the local Universe at $z \sim 0$, including in the Milky Way \citep{brodie06,baumgardt18}. As our small clusters will not survive to $z = 0$, the high-mass proto-GC candidates offer the chance to connect to local data on GC ages, mass functions, and abundance patterns, as well as IMBH candidates \citep{haberle24}.

By resolving the formation of dense, bound clusters in their full cosmological context, our simulations provide a sampling of the initial conditions these pathways require. Future work can use VESTRAL results to inform models on IMBH formation via runaway collisions, accretion-driven growth, and/or hierarchical BH mergers, as well as the formation of high-mass proto-globular clusters within the first galaxies.


\section{Summary and Conclusions} \label{sec_conclusions}

In this paper we study the formation of stellar clusters in high-redshift galaxies. To do so, we use VESTRAL, a new suite of high-resolution, star-by-star cosmological hydrodynamical galaxy formation simulations. With a baryon mass resolution of 3\msun, we resolve the collapse of gas to $\sim 0.1$\,pc scales, as well as the interactions of individual stars with their surrounding interstellar medium. As a result, these simulations self-consistently resolve the formation of dense, gravitationally bound star clusters. Our main results are:

\begin{itemize}
    \item VESTRAL galaxies naturally form up to a few thousand dense star clusters each from $5.5 < z < 14$. They range in mass from $\sim 100$\msun to $\sim 10^5$\msun, with rare examples of high-mass clusters at $\gtrsim 10^5$\msun. The star cluster mass function is steeply declining and has a power-law slope of $\sim -2$, i.e. low-mass clusters are much more numerous than high mass clusters (Figure \ref{fig_clusters_massfunc}). Their sizes (half-mass radii) range from $0.05 - 20$\,pc. More massive clusters are larger, but the size-mass relation is shallow (Figure \ref{fig_clusters_sizes}).
    \item The star cluster formation rate is highly stochastic in time (Figure \ref{fig_ages}), and preferentially occurs in extreme, high-pressure, short free-fall time environments during periods of mergers, high inflow rates, turbulence, and rapid gas compression (Figure \ref{fig_prof2d}).
    \item Clusters form quasi-instantaneously, with age spreads \mbox{$\sigma < 100\,\rm{kyr}$} to $\sim$\,a few Myr, increasing with cluster mass (Figure \ref{fig_ages}). Their birth clouds are dispersed, and star formation terminated, due to strong local radiative feedback from massive stars before the first supernovae (Figure \ref{fig_birth_sequence}). As a result, cluster gas fractions drop to zero after $\sim 1$\,Myr, and the vast majority are gas (and dark matter) free (Figure \ref{fig_fgas}).
    \item Our star-by-star evolutionary models and discrete IMF sampling give a positive correlation between cluster mass and the mass of the most massive member star. Simultaneously, star clusters host stellar remnant populations of white dwarfs, neutron stars, and black holes, the latter with masses up to $\sim 100$\msun (Figure \ref{fig_members}). The small sizes of clusters lead to high central surface densities up to $\sim 10^6 \,\rm{M}_\odot \,\rm{kpc}^{-2}$. These values are comparable to our most compact galaxies, that are comparable to inferences from strongly lensed JWST systems at $z \gtrsim 6$ (Figure \ref{fig_surfdens}).
    \item The star cluster formation efficiency $\Gamma = M_{\rm cl} / M_{\star}$ is high, and highly variable. The mean young cluster (10\,Myr) value is $\bar{\Gamma}_{10} \sim 65$\% across all galaxies, while the mean $\bar{\Gamma}_{100} \sim 45$\% for older clusters. This age-dependent trend is qualitatively consistent with, but smaller in strength than expected by, low redshift observations. There is an anti-correlation between $\Gamma$ and galaxy mass, and a tentative non-monotonic behavior of $\Gamma$ with star formation rate surface density $\Sigma_{\rm SFR}$ (Figure \ref{fig_cfe}).
    \item We resolve star clusters down to masses of $\sim 60-80$\msun, a threshold set by our mass resolution. Simultaneously, the sizes of these small clusters are largely dictated by the gravitational softening length. Their long-term dynamical evolution is not directly captured, as we do not include collisional dynamics (Section \ref{sec_discussion}). Based on collisional N-body star cluster models, we expect much greater evolution on the size-mass plane (Figure \ref{fig_sizemass_evo}), i.e. we can primarily study the formation, birth conditions, and young cluster properties in VESTRAL.
\end{itemize}

Future analyses can explore the survival and disruption of VESTRAL star clusters, their orbits within their host galaxies, cluster mergers and hierarchical assembly, and their contribution to the growth, alongside in-situ formation, of nuclear star clusters (\textcolor{blue}{Pillepich et al. in prep}), as well as their metallicity, metal abundance patterns, and self-enrichment, and direct observability with JWST via detailed forward modeling. Simultaneously, next-generation simulations can combine (i) high-resolution, star-by-star IMF-sampled star formation and feedback models with (ii) larger cosmological samples, particularly higher mass galaxies and following evolution to lower redshift, (iii) methods for explicitly or implicitly resolving the collisional stellar dynamics inside star clusters, and (iv) improved physics including more sophisticated stellar evolution models that also consider multiplicity. This will allow us to interpret the emerging JWST view of compact star-forming structures at $z \gtrsim 6$ within a predictive theoretical framework for the formation, evolution, and observability of star clusters at cosmic dawn.


\section*{Data Availability}

Data related to this publication is available on request from the corresponding author. The simulations themselves will be publicly released in the future, with data and access structures similar to the IllustrisTNG release \citep{nelson19a}.

\section*{Acknowledgements}

DN thanks Michela Mapelli for comments and suggestions on the paper, as well as Manuel Arca Sedda and Rainer Spurzem for additional inputs. DN thanks Chris Byrohl, Simon Glover, Kiara Jacob, Akanksha Kapahtia, Shalini Kurinchi-Vendhan, Anirudh Ravishankar, Eric Rohr, and Bipradeep Saha for early insights into the simulations.
DN acknowledges funding from the Deutsche Forschungsgemeinschaft (DFG) through an Emmy Noether Research Group (grant number NE 2441/1-1). AP acknowledges funding by the European Union (ERC, COSMIC-KEY, 101087822, PI: Pillepich). This work is supported by the Deutsche Forschungsgemeinschaft (DFG, German Research Foundation) under Germany's Excellence Strategy EXC 2181/1 - 390900948 (the Heidelberg STRUCTURES Excellence Cluster). RSK acknowledges financial support from the ERC via Synergy
Grant ``ECOGAL'' (project ID 855130) and from the DFG in project
``STARCLUSTERS'' (funding ID KL 1358/22-1). The simulations have been partly run on compute time awarded under the CosmoGASSISM project on the HoreKa and HoreKa 2 supercomputers at the National High-Performance Computing Center NHR@KIT, funded by the Ministry of Science, Research and the Arts Baden-Württemberg, by the Federal Ministry of Education and Research, and the state governments participating in the National High-Performance Computing (NHR) joint funding program (Project ID p0024779, PIs: Nelson/Smith). The authors acknowledge support by the High Performance and Cloud Computing Group at the Zentrum für Datenverarbeitung of the University of Tübingen, the state of Baden-Württemberg through bwHPC and the German Research Foundation (DFG) for funding under Project number 455787709 (bwForCluster BinAC 2). Additional simulations and analysis has used the Vera cluster of the Max Planck Institute for Astronomy (MPIA), as well as the Raven and Viper clusters, all operated by the Max Planck Computational Data Facility (MPCDF).

\bibliographystyle{aa}
\bibliography{refs}

\clearpage
\appendix

\section{Resolution Convergence}

\begin{figure}
\centering
\includegraphics[angle=0,width=0.47\textwidth]{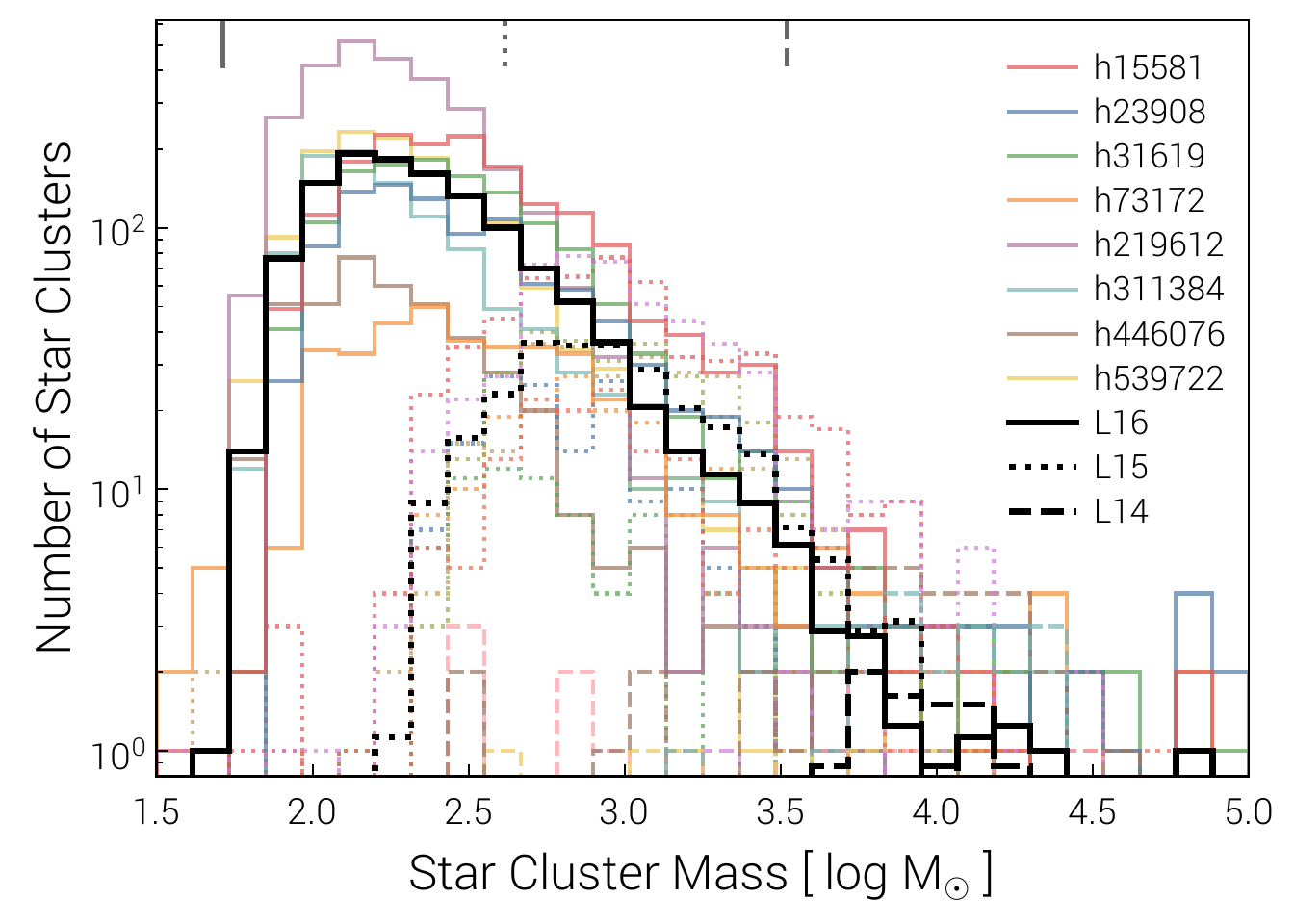}
\caption{ Numerical resolution convergence of the star cluster mass function in VESTRAL. The same halos from the main text are repeated, with the same colors, but each is shown for all three of our resolution levels: from lowest (L14; $190$\msun baryon mass; dashed), middle (L15; $24$\msun; dotted), to highest (L16; $3$\msun; solid). The stacked mean mass functions, across all halos, are overlaid in black. The short vertical lines mark the corresponding 20 particle resolution limits, as in Figure \ref{fig_clusters_massfunc}.
 \label{fig_mass_convergence}}
\end{figure}

Figure \ref{fig_mass_convergence} assesses the numerical convergence of the star cluster mass function in VESTRAL. For every VESTRAL simulation, we run a 3-level resolution convergence study to assess the numerical convergence of our results \citep[see][]{nelson27a}. These three levels are L14, our lowest, with $190$\msun baryon mass resolution (dashed lines); L15, the middle, with $24$\msun baryon mass resolution (dotted lines); and L16, the highest, with $3$\msun baryon mass resolution (solid lines).

In this panel, we again show each galaxy from the main text, with the same colors, at all three resolution levels. Stacking across these systems, the mean mass functions are overlaid in black. We clearly see that L14 provides insufficient resolution to capture star clusters. It therefore misses, to a large degree, the clustered nature of star formation. In contrast, L15 already has a well-defined cluster mass function, with a well-defined turnover at $\sim 1200$\msun, reflecting the resolution limit. L16 extends this mass function down to a turnover at $\sim 150$\msun. The high-mass end slopes between L15 and L16 are in reasonable agreement, suggesting that L15 is already capturing a reasonable representation of the star cluster population at $\gtrsim 10^3$\msun.

The short vertical lines at the top of the panel mark twenty times the baryon mass resolution. This is the minimum number of stars required by \textsc{Subfind} to identify and record the existence of a star cluster. This is $\sim 60$\msun at L16, assuming all stars have the same mean mass. However, discrete sampling given our IMF and split at $3$\msun between individual star particles and collective population star particles gives a mean expected mass for 20 stars of $79$\msun, and a median of $70$\msun.

We speculate that a future simulation at L17 ($0.38$\msun baryon resolution), i.e. individually resolving all stars down to a minimum mass of $\sim 0.5$\msun would shift the turn-over by a further factor of eight towards lower mass, reaching $\sim 18$\msun. This surpasses the empirical threshold for the lower mass limit of star clusters \citep{almeida25} and effectively reaches the $\sim 10$\msun theoretical lower limit \citep{lada03}, below which open clusters should lack enough gravity to survive internal dynamics and external galactic tides, leading to rapid dissolution.

\end{document}